%% file: main.tex
\documentclass[letterpaper,11pt]{article}
\pdfoutput=1 

\input{macros}

\title{The Complexity of Computing a Unique Nash Equilibrium}
\author{%
Abheek Ghosh\textsuperscript{1},
Paul W.\ Goldberg\textsuperscript{2}, and
Alexandros Hollender\textsuperscript{1}\\[0.5em]
{\small \textsuperscript{1}Technical University of Munich, Germany, \{\texttt{abheek.ghosh,alexandros.hollender}\}\texttt{@tum.de}}\\
{\small \textsuperscript{2}University of Oxford, UK, \texttt{paul.goldberg@cs.ox.ac.uk}}%
}
\date{}
 
\begin{document}

\maketitle

\begin{abstract}
The problem of computing a Nash equilibrium has been shown to be \ppad-complete, even in bimatrix games. However, this intractability result does not apply to bimatrix games that are promised to have a \emph{unique} equilibrium. Indeed, existing results do not preclude the existence of a polynomial-time algorithm for such games. In this work, we show that this problem is \uppad-complete, namely polynomial-time equivalent to the \ueol problem, instances of \eol that are promised to have a unique solution. This establishes that the problem is hard under some cryptographic assumptions, and at least as hard as solving Unique Sink Orientations and the P-matrix Linear Complementarity Problem. Our main technical contribution is a \emph{parsimonious} reduction from \eol to Nash equilibrium computation in bimatrix games.
\end{abstract}

\section{Introduction}

The Nash equilibrium is a fundamental concept in game theory, wherein every player has no reason to unilaterally deviate from their prescribed strategy. Nash~\cite{Nash50} proved that such an equilibrium always exists, which makes this notion very appealing as a solution concept from an economics perspective. However, subsequent work in computer science uncovered a fundamental issue that is of a computational nature: the problem of computing a Nash equilibrium is \ppad-complete, and thus very unlikely to admit a polynomial-time algorithm~\cite{DaskalakisGP09-Nash,ChenDT09-Nash}.

This intractability result holds even for two-player games, also known as \emph{bimatrix games}. Bimatrix games have additional structure that differentiates them from games with three or more players. Most notably:
(i) They always admit equilibria in rational numbers with polynomial bit-complexity, and (ii) The problem can be formulated as a Linear Complementarity Problem (LCP) and can be solved by a combinatorial algorithm due to Lemke and Howson~\cite{lemke1964equilibrium}. The \ppad-hardness of computing an equilibrium in bimatrix games serves as strong evidence that no polynomial-time algorithm exists for the problem. The two main arguments that support this are:
\begin{enumerate}
    \item The class \ppad contains many different problems for which no polynomial-time algorithm is known, despite extensive effort from different research communities.
    \item The non-existence of polynomial-time algorithms for \ppad-problems follows from various cryptographic assumptions~\cite{BitanskyPR15-Nash-crypto,ChoudhuriHKPRR19-Fiat-Shamir,JawaleKKZ21-PPAD-LWE,KalaiLV23-diffie-hellman-PPAD,ChenFJW25-PPAD-LWE}.
\end{enumerate}

Long before the discovery of computational intractability of Nash equilibrium, the notion had already been challenged for a much more apparent weakness: the lack of uniqueness. Indeed, a game can have multiple equilibria and so it is unclear which one will be or should be played, or how the players will coordinate on which one to play.

This motivates restricting our attention to games that have a unique Nash equilibrium. Indeed, in such games the unique Nash equilibrium is undeniably the most compelling solution concept. Furthermore, it turns out that the existing \ppad-hardness results do not extend to such games. This naturally leads to the following question:

\begin{quote}
\textit{Does restricting attention to bimatrix games that have a unique Nash equilibrium result in computational tractability?}
\end{quote}

In other words: If we are given a bimatrix game that is promised to have a unique Nash equilibrium, can we find that equilibrium in polynomial time?

\paragraph{Our contribution.} We show that the problem is unlikely to admit a polynomial-time algorithm. Namely, we characterize the complexity of the problem as follows.

\begin{theorem}\label{thm:unique-bimatrix-UPPAD-complete}
The problem of computing the Nash equilibrium in a bimatrix game promised to have a unique such equilibrium is \uppad-complete.
\end{theorem}

The class \uppad, which we introduce here and which stands for \emph{Unique-\ppad}, is the set of all \tfnp promise problems that reduce to the \ueol problem. \ueol is itself a promise problem: it is defined by only considering \eol instances that are promised to have a unique solution.

So why should we believe that \uppad is a class that contains hard problems? The evidence is similar in nature to what we have for \ppad:
\begin{enumerate}
    \item The class \uppad contains various problems for which no polynomial-time algorithms are known, despite extensive effort from different research communities. For example: the P-matrix Linear Complementarity Problem (P-LCP) and Unique Sink Orientations (USO).\footnote{This follows from the work of Fearnley et al.~\cite{FearnleyGMS20-UEOPL} who proved membership of these problems in the class \promiseUEOPL, which is easily seen to be a subset of \uppad. Until very recently, the list of challenging problems in \uppad would also have included Simple Stochastic Games (SSG) and the problem of finding the fixed point of a contraction map, but recent preprints released by OpenAI seem to provide polynomial-time algorithms for these problems.}
    \item The non-existence of polynomial-time algorithms for \uppad-problems follows from various cryptographic assumptions~\cite{BitanskyPR15-Nash-crypto,HubacekY20-CLS-hardness,GargPS16-Nash-crypto-revisit,KomargodskiS19-PPAD-FE}.\footnote{Namely, all the cryptographic hardness results obtained for \ppad through the \svl problem also apply to \uppad. This is because \svl reduces to \ueol~\cite{BitanskyPR15-Nash-crypto,HubacekY20-CLS-hardness}. However, more recent cryptographic hardness results obtained for \ppad through the \rsvl problem~\cite{ChoudhuriHKPRR19-Fiat-Shamir,JawaleKKZ21-PPAD-LWE,KalaiLV23-diffie-hellman-PPAD,ChenFJW25-PPAD-LWE} do not apply to \uppad, since it is not clear whether \rsvl reduces to \ueol. In more detail, \rsvl lies in the class \UEOPL, whereas \svl lies in \promiseUEOPL. It is immediate that \promiseUEOPL is a subclass of \uppad, but it is not clear if \UEOPL is a subclass of \uppad.}
\end{enumerate}
No hardness result was previously known for unique equilibrium computation in bimatrix games. For three-player games with a unique equilibrium, Etessami and Yannakakis~\cite{EtessamiY10-FIXP} showed that computing an exact Nash equilibrium is at least as hard as the SQRT-SUM and PosSLP problems. Exact equilibrium computation for games with three or more players is qualitatively different from the bimatrix case, because the equilibria can be irrational. In fact, the problem of computing an equilibrium in an arbitrary three-player game is \fixp-complete, a class for which it is not known whether it lies in \fnp. In contrast, for bimatrix games, computing an exact equilibrium is in \tfnp. In particular, a reduction from SQRT-SUM or PosSLP to exact equilibrium computation in bimatrix games would imply that the corresponding problem lies in \np. Since neither SQRT-SUM nor PosSLP is known to lie in \np, such a reduction would resolve a longstanding open problem.

For the problem of computing a \emph{symmetric} equilibrium in a symmetric bimatrix game that is promised to have a unique \emph{symmetric} equilibrium, Mehta~\cite[Discussion above Corollary~4.6]{Mehta18-constant-rank} proved that it is at least as hard as finding the fixed point of a \linearfixp instance that is promised to have a unique fixed point.\footnote{See also \cite{AdlerV13-LCP-to-bimatrix}.} However, as already noted by Mehta, the well-known reduction from symmetric equilibrium computation to standard (not necessarily symmetric) equilibrium computation introduces additional solutions, and thus her result only yields hardness for equilibrium computation in bimatrix games that are promised to have a \emph{convex} set of equilibria~\cite[Theorem~4.7]{Mehta18-constant-rank}.

Our results strengthen this in multiple ways. First of all, our hardness result applies to bimatrix games with \emph{unique} equilibria. Second, we show \uppad-completeness, which in particular implies hardness under some cryptographic assumptions. Last, but not least, we also show hardness of approximation, whereas the results by Mehta~\cite{Mehta18-constant-rank} only apply to exact equilibria.\footnote{Computing an exact equilibrium is known to be polynomial-time equivalent to computing an $\eps$-Nash equilibrium where $\eps$ is allowed to be inverse-exponential. In contrast, our hardness result applies to inverse-polynomial $\eps$.} Namely, we in fact show the following stronger hardness result.

\begin{theorem}\label{thm:unique-bimatrix-UPPAD-complete-approx}
In bimatrix games promised to have a unique equilibrium, computing an $\eps$-Nash equilibrium is \uppad-hard, even for some inverse-polynomial $\eps$.
\end{theorem}

Since a quasi-polynomial-time approximation scheme (QPTAS) is known for the problem of computing an approximate Nash equilibrium in any bimatrix game~\cite{LiptonMM03-Nash}, this is the best \uppad-hardness of approximation result one could hope for. Furthermore, this result also implies the first hardness result for computing an approximate Nash equilibrium in a game with three or more players that is promised to have a unique equilibrium. Indeed, the aforementioned results of Etessami and Yannakakis~\cite{EtessamiY10-FIXP} for three-player games do not apply to approximate equilibria.\footnote{Their results apply to strong approximate equilibria, i.e., to strategy profiles that are near the equilibrium, but not to approximate equilibria, i.e., strategy profiles that are almost at equilibrium.}

In order to obtain our hardness result, we devise a reduction that takes an \eol instance with a unique solution and constructs a bimatrix game with a unique equilibrium. In fact, our reduction has a stronger property: it is \emph{parsimonious}. This means that given any \eol instance $I$, we construct a bimatrix game where the Nash equilibria are in one-to-one correspondence with the solutions of $I$.

\begin{theorem}\label{thm:unique-bimatrix-parsimonious}
There exists a polynomial-time parsimonious reduction from \eol to the problem of computing a Nash equilibrium in a bimatrix game.
\end{theorem}

This answers a question mentioned by Chen et al.~\cite[Section 10.2]{ChenDT09-Nash}, and attributed to Vijay Vazirani, about the existence of such a reduction. We note that it is known that counting the number of equilibria in a bimatrix game is computationally hard~\cite{GilboaZ1989-Nash-decision,ConitzerS08-Nash}.

\paragraph{Open problems.}
Our work raises some interesting directions for future work, including:
\begin{enumerate}
    \item Is $\uppad = \ppad$? It seems very challenging to reduce \eol to \ueol, because we would have to find a way to make one line out of many. Can one show a black-box separation between the two classes?
    \item As mentioned above, only some of the older cryptographic hardness results for \ppad also apply to \uppad. Can one extend the more recent results (e.g., \cite{ChoudhuriHKPRR19-Fiat-Shamir,JawaleKKZ21-PPAD-LWE,KalaiLV23-diffie-hellman-PPAD,ChenFJW25-PPAD-LWE}) so they also hold for \uppad?
    \item Do bimatrix games with unique equilibria admit a PTAS? Rubinstein~\cite{Rubinstein16-two-player} has shown that this is not the case for general bimatrix games under the ETH for \ppad. Can one show a similar result for games with unique equilibria (with an appropriate assumption)?
    \item Despite some effort, we were not able to reduce the problem of finding the fixed point of a linear arithmetic circuit~\cite{EtessamiY10-FIXP} promised to have a unique fixed point to \ueol.\footnote{Instead, we obtain a reduction from bimatrix games with unique equilibria to \ueol by using the Lemke-Howson algorithm.} Does such a reduction exist?
\end{enumerate}

\subsection{Technical Overview}

In prior work, the \ppad-hardness of computing a Nash equilibrium in bimatrix games is established through a chain of reductions:
\begin{itemize}
    \item STEP I: Reduce \eol to the generalized circuit problem (\gcircuit)
    \item STEP II: Reduce from \gcircuit to Nash equilibrium in bipartite polymatrix games
    \item STEP III: Reduce from bipartite polymatrix games to bimatrix games
\end{itemize}

Unfortunately, in each of those three steps, the existing reduction does not maintain the uniqueness of a solution. We observe that for step II, there is a fundamental obstacle: it is impossible to construct a gadget that always perfectly encodes a \gcircuit gate without introducing additional solutions. We fix this by showing that \gcircuit remains hard even if it has a unique solution \emph{and} the unique solution avoids hitting any truncation point of any gate. In particular, we thus need to come up with a new reduction from \ueol to \gcircuit that ensures that these two properties hold. Some highlights include a new version of discrete Brouwer, together with a more involved version of the snake embedding construction~\cite{ChenDT09-Nash}.

In \cref{sec:ugcircuit}, we show that \gcircuit is \uppad-hard, even when it is promised to have a unique solution and when the unique solution is promised to avoid every truncation point. All reductions showing hardness of \gcircuit proceed by reducing from some discrete Brouwer problem and using the ``bit extraction'' technique to connect the continuous \gcircuit problem with the discrete Brouwer problem. This bit extraction has to fail at some points, but prior work has shown how to handle that. Unfortunately, in existing reductions, solutions occur at points where the bit extraction fails. The values in the \gcircuit instance are difficult to control at such points and, even when a solution is supposed to occur there, it is very hard to control \emph{how many} solutions occur. To address this, we develop a new framework that ensures that solutions occur at points that are \emph{far away} from any point where bit extraction fails.

In \cref{sec:circuit2poly}, we reduce \gcircuit to Nash equilibrium computation in bipartite polymatrix games.
As with reductions in the literature, we simulate each gate of \gcircuit with a small polymatrix subgame, while also ensuring uniqueness.
Crucial in this reduction is the assumption that the \gcircuit problem avoids truncation points at the unique solution.
We explain in detail why this is needed in the section.

In \cref{sec:poly2bi}, we provide a parsimonious reduction from bipartite polymatrix games to bimatrix games.
Polymatrix-to-bimatrix reductions are standard in the literature, e.g., \cite{ChenDT09-Nash}.
However, these reductions do not ensure the uniqueness requirement.
In our construction, the actions and payoffs are designed so that the incentives of the polymatrix game are exactly replicated in the bimatrix game.
We do this by creating two types of actions in the game: primary and secondary. The primary actions encode the payoff structure of the polymatrix game, while the secondary actions provide incentives to ensure that the subgame corresponding to the primary actions exactly simulates the underlying polymatrix game.

\bigskip

Membership of the problem in \uppad follows by combining various existing results; see \cref{sec:membership} for the details.

\section{Preliminaries}
Let $[n]$ denote the set $\{1, 2, \ldots, n\}$.
For a finite set $S$, let $\Delta(S)$ denote the $(|S|-1)$-dimensional simplex, i.e., all probability distributions over $S$.

\subsection{Games and Equilibria}
In a finite game, there are $n$ players.
Player $i$ has a finite set of actions $\cA_i$. Let $\cA = \prod_{i \in [n]} \cA_i$.
Player $i$ has a payoff function $u_i: \cA \to \bR$.
Given the actions of all players $(a_1, a_2, \ldots, a_n) \in \cA$,
player $i$ gets a payoff of $u_i(a_1, \ldots, a_n)$.
The players may also play mixed strategies, i.e., player $i$ can play a distribution $x_i \in \Delta(\cA_i)$ over her actions $\cA_i$, where $x_i(a_i)$ denotes the probability of playing $a_i$.
Given the mixed strategies of all players $(x_1, x_2, \ldots, x_n) \in \prod_{i \in [n]} \Delta(\cA_i)$, called a strategy profile, player $i$ gets an expected utility of
$u_i(x_1, \ldots, x_n) = \sum_{(a_1, \ldots, a_n) \in \cA} u_i(a_1, \ldots, a_n) \prod_{j \in [n]} x_j(a_j)$.

For a distribution $x_i \in \Delta(\cA_i)$, let the support of $x_i$ be denoted by $\supp(x_i) = \{ a_i \in \cA_i \mid x_i(a_i) > 0 \}$.
We next define relevant equilibrium concepts in finite games.

\begin{definition}[$\eps$-Approximate Nash Equilibrium ($\eps$-NE)]
A strategy profile $(x_1, x_2, \ldots, x_n) \in \prod_{i} \Delta(\cA_i)$ is an $\eps$-approximate Nash equilibrium ($\eps$-NE) for $\eps \ge 0$ if for every player $i \in [n]$ and deviation $y_i \in \Delta(\cA_i)$,
\[
    u_i(x_1, \ldots, x_n) \ge u_i(x_1, \ldots, x_{i-1}, y_i, x_{i+1}, \ldots, x_n) - \eps.
\]
In other words, every player's utility at the $\eps$-NE is at most $\eps$ less than the utility for any deviation. A $0$-approximate Nash equilibrium ($0$-NE) is a Nash equilibrium (NE).
\end{definition}

\begin{definition}[$\eps$-Approximate Well-Supported Nash Equilibrium ($\eps$-WSNE)]
A strategy profile $(x_1, x_2, \ldots, x_n) \in \prod_{i} \Delta(\cA_i)$ is an $\eps$-approximate well-supported Nash equilibrium ($\eps$-WSNE) for $\eps \ge 0$ if for every player $i \in [n]$, action $a_i \in \supp(x_i)$, and deviation $y_i \in \Delta(\cA_i)$
\[
    u_i(x_1, \ldots, x_{i-1}, a_i, x_{i+1}, \ldots, x_n) \ge u_i(x_1, \ldots, x_{i-1}, y_i, x_{i+1}, \ldots, x_n) - \eps.
\]
In other words, every player's utility for any action in the support of their $\eps$-WSNE strategy is at most $\eps$ less than the utility for any deviation.
\end{definition}
Note that every $\eps$-WSNE is also an $\eps$-NE. When studying $\eps$-NE and $\eps$-WSNE, especially when studying their computation, the total payoffs of each player are normalised to $[0,1]$.

We focus on bimatrix and polymatrix games in this paper. Next, we describe these games and the corresponding equilibrium computation problems. Throughout the paper, we assume that all payoffs are given as rational numbers for equilibrium computation.

\begin{definition}[\bimat]
An instance of the \bimat problem is given using a bimatrix game as follows:
There are two players, the row player and the column player, with $m$ and $n$ actions, respectively.
The $m \times n$ payoff matrices $A$ and $B$ represent players' payoffs.
If the row player plays $i$ and the column player plays $j$, then the two players get payoffs of $A_{ij}$ and $B_{ij}$, respectively.
The task is to find an NE of the given bimatrix game.
\end{definition}
$\eps$-NE-\bimat and $\eps$-WSNE-\bimat are variants of the \bimat problem when the task is to compute an $\eps$-NE or an $\eps$-WSNE, respectively, instead of an NE.
We define the \ubimat problem to be the \bimat problem with the promise that every instance has a unique NE; $\eps$-NE-\ubimat and $\eps$-WSNE-\ubimat are defined analogously.

\begin{definition}[\polymat]
An instance of the \polymat problem is given using a polymatrix game as follows:
There is a set of $n$ players denoted by $[n] = \{ 1, 2, \ldots, n \}$.
Player $i \in [n]$ has the finite set of actions $\cA_i$.
Let $a_i \in \cA_i$ be the action of player $i$.
The payoff of player $i$ from the subgame associated with player $j \neq i$ is determined by the $|\cA_i| \times |\cA_j|$ payoff matrix $A^{ij}$, where player $i$ gets a payoff of $A^{ij}_{a_i a_j}$ from this subgame if $i$ plays $a_i$ and $j$ plays $a_j$.
Given the actions of all players $(a_1, \ldots, a_n)$, the payoff of player $i$ is equal to $\sum_{j \neq i} A^{ij}_{a_i a_j}$.
The task is to find an NE of the given polymatrix game.
\end{definition}

We can view a polymatrix game as a directed graph, where the players correspond to the vertices, and there is an edge from player $j$ to player $i$ if $A^{ij} \neq 0$.
We call this underlying graph the game's interaction graph.
We can assign standard graph-theoretic properties of the interaction graph to the game:
\emph{in-degree}: maximum number of incoming edges for any vertex;
\emph{out-degree}: maximum number of outgoing edges for any vertex;
\emph{degree}: maximum number of neighbours of any vertex in the underlying undirected graph;
\emph{$k$-colourable}: each vertex can be assigned a colour in $[k]$ such that no neighbours (vertices with an edge between them) have the same colour;
\emph{bipartite} means $2$-colourable.

We define the \bipolymat problem as the \polymat problem restricted to bipartite polymatrix games.
We define the \upolymat and \ubipolymat problems to be the \polymat and \bipolymat problems with the promise that every instance has a unique NE.
The $\eps$-NE and $\eps$-WSNE variants of these problems are defined as for bimatrix games.

\subsection{Promise-\tfnp and \uppad}

We consider promise-\tfnp problems in this paper. Such a problem is defined by:
\begin{itemize}
    \item a polynomial-time decidable and polynomially balanced\footnote{See, e.g., \cite{MegiddoP91-TFNP} for a definition of a polynomially balanced relation.} relation $R \subseteq \{0,1\}^* \times \{0,1\}^*$, and
    \item a subset $P \subseteq \{0,1\}^*$ of the set of instances.
\end{itemize}
The problem is in promise-\tfnp if for every instance $x \in P$, there exists a solution $y$ such that $(x,y) \in R$. $P$ is called the promise set of instances. We say that an algorithm solves the promise-\tfnp problem $(R,P)$, if on any input $x \in P$, it outputs some $y \in \{0,1\}^*$ such that $(x,y) \in R$. Note that the algorithm is allowed to behave arbitrarily on inputs $x \notin P$.

The usual \tfnp problems, namely the non-promise problems, can be viewed as the special case of promise-\tfnp problems for which the promise set is $P = \{0,1\}^*$. It is well known that a \tfnp problem cannot be \np-hard, unless $\np = \conp$~\cite{MegiddoP91-TFNP}. However, this is not true in general for promise-\tfnp problems. Consider for example the problem of finding a satisfying assignment to a $3$-SAT formula, under the promise that it is satisfiable. This problem is \np-hard. Indeed, suppose that we had an algorithm for this promise problem. Given an arbitrary $3$-SAT formula $\phi$, run the algorithm on $\phi$. If the output is a satisfying assignment, accept; otherwise, reject. If $\phi$ is satisfiable, the promise is satisfied and the algorithm must output a satisfying assignment. If $\phi$ is unsatisfiable, no satisfying assignment exists, so no matter what the algorithm outputs, it will be rejected.

In order to ensure that we do not consider promise-\tfnp problems that could be \np-hard, we restrict our attention to promise-\tfnp problems that can be reduced to some problem that lies in standard \tfnp (i.e., without a promise).

\paragraph{\textbf{Reductions among promise-\tfnp problems.}}
The notion of reduction we use is the natural promise version of the standard polynomial-time many-one reduction used for \tfnp problems.

\begin{definition}
A polynomial-time many-one reduction from a promise-\tfnp problem $(R_1,P_1)$ to a promise-\tfnp problem $(R_2,P_2)$ is a pair of polynomial-time computable functions $(f,g)$ such that:
\begin{itemize}
    \item for any $x_1 \in P_1$ we have $f(x_1) \in P_2$, and
    \item for any $x_1 \in P_1$ and $y_2 \in \{0,1\}^*$ we have
    $$(f(x_1), y_2) \in R_2 \implies (x_1, g(x_1,y_2)) \in R_1.$$
\end{itemize}
\end{definition}

Namely, the reduction must map instances that satisfy the promise $P_1$ to instances that satisfy the promise $P_2$, and it must also be able to efficiently recover a solution of the original instance from any solution of the mapped instance. When $P_1 = P_2 = \{0,1\}^*$, this definition corresponds to the usual notion of reduction used for \tfnp problems.

In this paper, we will be particularly interested in reductions that maintain the number of solutions.

\begin{definition}
A polynomial-time many-one reduction $(f,g)$ from problem $(R_1,P_1)$ to $(R_2,P_2)$ is \emph{parsimonious}, if for each $x_1 \in P_1$ there is a bijection between solutions to instance $x_1$ of $R_1$ and solutions to instance $f(x_1)$ of $R_2$. In other words, for each $x_1 \in P_1$ we have
$$|\{y_1: (x_1,y_1) \in R_1\}| = |\{y_2: (f(x_1),y_2) \in R_2\}|.$$
\end{definition}

Although we define parsimonious reductions for the general setting of promise-\tfnp problems here, the parsimonious reductions we provide in this paper are between standard (non-promise) \tfnp problems.

One can also define a stronger version of a parsimonious reduction that also requires the bijection to be computable in polynomial time. All of our parsimonious reductions in this paper satisfy this stronger requirement: the polynomial-time computable function $g$ that maps back solutions is a bijection on the solution spaces and, in addition, its inverse can also be computed in polynomial time.

\paragraph{\textbf{\ueol and \uppad.}}

The \eol problem~\cite{Papadimitriou94-TFNP-subclasses,DaskalakisGP09-Nash}, which is the canonical problem defining the class \ppad, is defined as follows: given a directed graph where every vertex has in- and out-degree at most 1, and a source in that graph, output a sink, or any other source. It is not hard to see that such a solution is guaranteed to exist: it suffices to follow the path starting at the known source vertex. However, it is not clear how to find a solution efficiently, because the graph is not given explicitly, but only implicitly, which allows its size to be exponential in its description. The class \ppad is defined as the set of all \tfnp problems that admit a polynomial-time many-one reduction to \eol.

A particular promise version of \eol which will be of interest to us is \ueol. This is just \eol with the promise that exactly one solution exists. In particular, this means that the graph of a \ueol instance consists of a single directed line starting at the known source vertex and ending at the unique solution, as well as of any number of directed cycles.

\begin{definition}[\eol and \ueol]
The \eol problem is defined as the following \tfnp problem:

\noindent\textbf{Input}: Boolean circuits $S,P : \{0,1\}^n \to \{0,1\}^n$ with $P(0^n) = 0^n \neq S(0^n)$.

\noindent\textbf{Output}: $v \in \{0,1\}^n$ such that $P(S(v)) \neq v$ \textit{(a sink)} or $S(P(v)) \neq v \neq 0^n$ \textit{(a source that is not $0^n$)}.

\noindent\ueol additionally has the promise that there is a unique $v \in \{0,1\}^n$ that satisfies the solution condition.
\end{definition}

In this formalization of the problem, $0^n$ is the known source, and $S$ and $P$ are the successor and predecessor circuits, respectively. There is a directed edge from $u$ to $v$ if $u \neq v$, $S(u) = v$, and $P(v) = u$. In the input and output conditions above, we take $S(v)=v$ if $v$ has no outgoing edge and $P(v)=v$ if $v$ has no incoming edge. The condition $P(0^n) = 0^n \neq S(0^n)$ can be enforced syntactically, so \eol is not a promise problem (unlike \ueol).

The class \uppad, which we introduce here, can then be defined as follows.

\begin{definition}[\uppad]\label{def:uppad}
The class \uppad is the set of all promise-\tfnp problems that admit a polynomial-time many-one reduction to \ueol.
\end{definition}

\section{Hardness of \ugcircuit}
\label{sec:ugcircuit}

\begin{definition} \label{def:gcircuit}
An instance of the \gcircuit problem is given by an error parameter $\eps \in [0,1]$, a set of nodes $V$, and a set of gates $T$. Each gate in $T$ is described by a tuple $(u,v,w,a,b,c)$, where
\begin{itemize}
    \item $u,v,w \in V$: $u$ and $v$ are the input nodes, and $w$ is the output node. We require that $w \notin \{u,v\}$, but $u=v$ is allowed.
    \item $a, b, c \in \mathbb{Q}$ are the rational coefficients of the gate.
\end{itemize}
Additionally, we require that each node in $V$ is the output of exactly one gate.

A solution to the instance is an assignment $\valonly \colon V \to [0,1]$ that $\eps$-satisfies all the gates, i.e., for each gate $(u,v,w,a,b,c)$ in $T$ we have
$$\val{w} = \trunc[a \cdot \val{u} + b \cdot \val{v} + c \pm \eps]$$
where $\trunc \colon \mathbb{R} \to [0,1]$ denotes truncation to the interval $[0,1]$, i.e., $\trunc[s] := \min\{1,\max\{0,s\}\}$ for any $s \in \mathbb{R}$. The notation $\trunc[s \pm \eps]$ means that there exists an error $e \in [-\eps, \eps]$ for which the output equals $\trunc[s + e]$.
The error is applied before truncation, so the output must be exactly $0$ when $s < -\eps$, and exactly $1$ when $s > 1 + \eps$.
\end{definition}

A somewhat more general version of the \gcircuit problem was first introduced and proved \ppad-hard by Chen et al.~\cite{ChenDT09-Nash} when $\eps$ is inverse-polynomial. Rubinstein~\cite{Rubinstein18-Nash-inapproximability} then showed that the problem remains \ppad-hard even for constant $\eps$. The version defined here can easily be seen to also be \ppad-hard (see, e.g., \cite{FRGHLP23-FPA,DeligkasFHM24-pure-circuit}). Furthermore, it lies in \ppad even for $\eps = 0$. In particular, an exact rational solution with polynomial bit complexity is always guaranteed to exist.

Here we show a more refined hardness result for the problem by providing a \emph{parsimonious} reduction from \eol.

\begin{theorem}\label{thm:gcircuit-pars}
There exists a constant $\eps > 0$ such that \eol can be reduced in polynomial time to \gcircuit with error parameter $\eps$. Additionally, the reduction has the following properties:
\begin{enumerate}
    \item \label{thm:gcircuit-pars:bijection}
    There is a bijection between solutions of the \eol instance and \emph{exact} solutions of the \gcircuit instance (i.e., replacing $\eps$ by $0$).

    \item \label{thm:gcircuit-pars:avoid-truncation}
    For any exact solution $\valonly$ of the \gcircuit instance, and for any gate $(u,v,w,a,b,c)$, it holds that $a \cdot \val{u} + b \cdot \val{v} + c \notin \{0,1\}$ (i.e., exact solutions do not hit any of the truncation points).

    \item \label{thm:gcircuit-pars:degree}
    The \gcircuit instance has constant degree, i.e., every node is used as an input to some gate at most a constant number of times.

    \item \label{thm:gcircuit-pars:bound}
    There exists a constant $C > 0$ such that for any gate $(u,v,w,a,b,c)$ of the \gcircuit instance we have $\max\{|a|, |b|, |c|\} \leq C$.
\end{enumerate}
\end{theorem}

If we define the \ugcircuit problem to be the \gcircuit problem with the promise that a unique exact solution exists, then we obtain the following corollary.

\begin{corollary}
There exists a constant $\eps > 0$ such that \ugcircuit with error parameter $\eps$ is \uppad-hard. This holds even if the additional properties in the statement of \cref{thm:gcircuit-pars} hold.
\end{corollary}

In the rest of this section, we provide a proof of \cref{thm:gcircuit-pars}. First, in \cref{sec:newbrouwer} we introduce a discrete Brouwer problem, \newbrouwer, and provide a parsimonious reduction from \eol to it. The constructed instances satisfy some additional properties (see \cref{thm:newbrouwer}). Then, in \cref{sec:newbrouwer2gcircuit} we provide a parsimonious reduction from \newbrouwer (with these additional properties) to \gcircuit, with all the properties stated in \cref{thm:gcircuit-pars}. Together, these two reductions prove \cref{thm:gcircuit-pars}.

\subsection{The \newbrouwer Problem}
\label{sec:newbrouwer}

\begin{definition}
An instance of the \newbrouwer problem is given by a width parameter $m$, a dimension $d$, and a Boolean circuit $C \colon [m]^d \to \{\up, \down, 0\}^d$ satisfying:
\begin{itemize}
    \item (boundary conditions) for all $i \in [d]$, $C_i(p) \neq \down$ when $p_i = 1$, and $C_i(p) \neq \up$ when $p_i = m$
    \item ($\up$ cannot touch $\down$) for all $i \in [d]$, and for all $p, q \in [m]^d$, if $C_i(p) = \up$ and $C_i(q) = \down$, then $\|p-q\|_\infty \geq 2$.
\end{itemize}
A solution to the instance is a point $p \in [m]^d$ such that $C_i(p) = 0$ for all $i \in [d]$.
\end{definition}

The intuition behind this definition is as follows. The labels $\up$, $\down$, and $0$ describe in what direction the point is displaced in the corresponding coordinate. The boundary conditions ensure that no point is displaced out of the domain. The fact that $\up$ and $\down$ cannot touch directly in any given coordinate, but must instead have $0$ between them, ensures that a continuous interpolation of this discrete function does not introduce unwanted fixed points away from points that have all labels $0$. The existence of a point where all labels are $0$ can be argued using Brouwer's fixed point theorem on a continuous interpolation.

In this section, we prove the following.

\begin{theorem}\label{thm:newbrouwer}
There exists a constant $m$ such that \eol can be reduced in polynomial time to \newbrouwer with width parameter $m$. Additionally, the constructed instance $(m,d,C)$ of \newbrouwer has the following properties:
\begin{enumerate}
    \item[1.] There is a bijection between solutions of the \eol instance and solutions of the \newbrouwer instance.
    \item[2.] Any solution $p$ is at $\ell_\infty$-distance at least $2$ from the boundary. Additionally, for any dimension $i \in [d]$, it holds that for all $q$ with $\|p-q\|_\infty \leq 2$ we have
        \begin{itemize}
            \item $C_i(q) = \up$ if $q_i \in \{p_i - 2, p_i - 1\}$
            \item $C_i(q) = 0$ if $q_i = p_i$
            \item $C_i(q) = \down$ if $q_i \in \{p_i + 1, p_i + 2\}$
        \end{itemize}
        or the same conditions but with $\up$ and $\down$ swapped. Namely, for some $i \in [d]$ the conditions are satisfied as written, and for other $i \in [d]$ they are satisfied with $\up$ and $\down$ swapped.
    \item[3.] For any $p \in [m]^d$, one of the following holds:
    \begin{enumerate}
        \item[(a)] There exists $j \in [d]$ and $s \in \{\up, \down\}$ such that $C_j(q) = s$ for all $q$ with $\|p-q\|_\infty \leq 1$.
        \item[(b)] There exists a solution $q$ such that $\|p-q\|_\infty \leq 1$.
    \end{enumerate}
\end{enumerate}
\end{theorem}

\subsubsection{Hardness in 2D}

\begin{figure}[t]
\centering
\begin{tikzpicture}[
    x=0.52cm,
    y=0.52cm,
    >=stealth,
    redzero/.style={red!70!black, line width=1.2pt},
    bluezero/.style={blue!70!black, line width=1.2pt},
    eol/.style={black, densely dotted, line width=1.15pt, ->},
    sign/.style={font=\Large},
    zlab/.style={font=\Large},
    sol/.style={font=\large}
]

\draw[line width=1pt] (0,0) rectangle (22,22);

\def\s{0.70}
\def\b{1.70}
\def\yo{6.00}
\def\xo{5.00}
\def\yt{10.00}
\def\xt{10.00}

\node[zlab, red!70!black] at (1.7,22.73) {$0$};
\node[zlab, red!70!black] at (1.7,-0.62) {$0$};

\node[zlab, blue!70!black] at (-0.72,5.97) {$0$};
\node[zlab, blue!70!black] at (22.85,1.72) {$0$};

\draw[redzero]
    (\b,22)
    -- (\b,{\yo+\s})
    -- ({\xo-\s},{\yo+\s})
    -- ({\xo-\s},{\yt+\s})
    -- ({\xt-\s},{\yt+\s});

\draw[redzero]
    (\b,0)
    -- ({\b},{\yo-\s})
    -- ({\xo+\s},{\yo-\s})
    -- ({\xo+\s},{\yt-\s})
    -- ({\xt-\s},{\yt-\s})
    -- (\xt-\s,\yt+\s);

\draw[bluezero]
    (0,\yo)
    -- (\xo,\yo)
    -- (\xo,\yt)
    -- (\xt,\yt);

\draw[bluezero]
    (22,\b)
    -- ({\b+\s},\b)
    -- ({\b+\s},{\yo-2*\s})
    -- ({\xo+2*\s},{\yo-2*\s})
    -- ({\xo+2*\s},{\yt-2*\s})
    -- ({\xt},{\yt-2*\s})
    -- (\xt,\yt);

\draw[eol, black!45] (1.23,5.64) -- (5.34,5.63);
\draw[eol, black!45] (5.38,5.67) -- (5.38,9.62);
\draw[eol, black!45] (5.37,9.62) -- (9.03,9.62);

\node[sol] at (10.57,12.12) {solution};
\draw[->, line width=0.9pt] (10.71,11.54) -- (9.62,10.24);

\node[sign, red!70!black]  at (0.85,21.48) {$+$};
\node[sign, red!70!black]  at (2.48,21.47) {$-$};

\node[sign, blue!70!black] at (0.58,5.31) {$+$};
\node[sign, blue!70!black] at (0.58,6.63) {$-$};

\node[sign, red!70!black]  at (0.96,0.6) {$+$};
\node[sign, red!70!black]  at (2.51,0.62) {$-$};

\node[sign, blue!70!black] at (21.54,2.24) {$-$};

\draw[redzero] (14.00,12.40) rectangle (20.40,18.80);

\draw[bluezero] (14.70,13.10) rectangle (19.70,18.10);

\draw[redzero] (15.40,13.80) rectangle (19.00,17.40);

\draw[bluezero] (16.10,14.50) rectangle (18.30,16.70);

\draw[eol, black!45] (15.11,17.70) -- (19.23,17.70);
\draw[eol, black!45] (19.33,17.65) -- (19.33,13.46);
\draw[eol, black!45] (19.23,13.4) -- (15.15,13.4);
\draw[eol, black!45] (15.07,13.4) -- (15.06,17.66);

\node[sign, red!70!black]  at (15.76,15.99) {\small $-$};
\node[sign, red!70!black]  at (14.33,15.99) {\small $+$};
\node[sign, red!70!black]  at (13.63,15.99) {\small $-$};

\node[sign, blue!70!black] at (14.32,15.19) {\small $-$};
\node[sign, blue!70!black] at (15.69,15.2) {\small $+$};
\node[sign, blue!70!black] at (16.44,15.19) {\small $-$};

\node[sign, blue!70!black] at (21.53,1.24) {$+$};

\node[sign, red!70!black]  at (15.03,15.99) {\small $+$};

\node[sign, blue!70!black] at (15.03,15.19) {\small $+$};

\end{tikzpicture}
\caption{Schematic illustration of the two-dimensional construction. The red
curves indicate where the first coordinate is zero, and the blue curves
indicate where the second coordinate is zero. The dotted gray arrows indicate
the embedded End-of-Line paths. A solution occurs whenever red and blue zero
curves meet.}
\label{fig:2D-newbrouwer}
\end{figure}
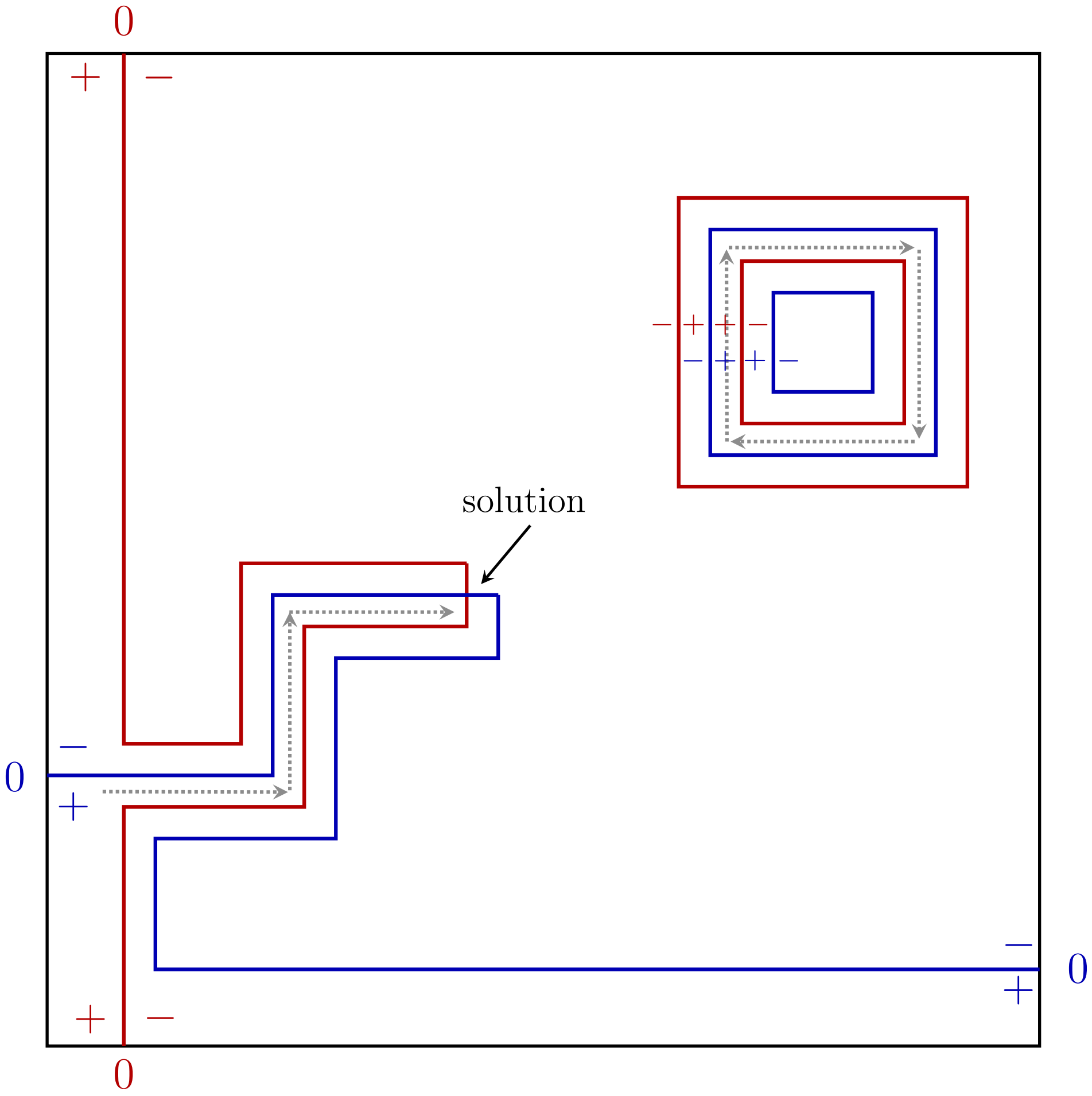

The first step of our reduction is to establish that the result holds when $d=2$ and $m$ is allowed to be exponentially large. We claim that there exists a polynomial-time reduction from \eol to 2-dimensional \newbrouwer that satisfies conditions 1, 2, and 3. Indeed, it is not too hard to construct such a reduction by using the ideas introduced by Chen and Deng~\cite{ChenD09-2D-Brouwer} to prove \ppad-hardness of 2-dimensional Brouwer problems. The main points to pay attention to in the construction are:
\begin{itemize}
    \item The embeddings of the paths corresponding to the \eol paths need to be constructed in such a way that a point $p$ where $C_1(p) = 0$ is always some constant distance away from any point $q$ with $C_2(q) = 0$, unless we are very close to the start or end of a path. This will ensure that condition 3 holds.
    \item As we reach the start or end of a path, exactly one point $p$ with $C_1(p) = 0 = C_2(p)$ must occur. This will ensure that condition 1 holds. Furthermore, we also make sure that this solution $p$ has a nice neighbourhood, in the sense mandated by condition 2. This last part can be achieved locally by rotating the regions where the labels are $0$ so that they cross each other in the desired manner.
    \item For the \eol path at the known source vertex, we design the boundary of the \newbrouwer instance in such a way that it satisfies the boundary condition and also yields the beginning of a path, without introducing any solution. The idea for this is standard, and with some care we can ensure that our conditions are satisfied there as well.
\end{itemize}
\cref{fig:2D-newbrouwer} shows a high-level illustration of the construction. Next, we give a high-level description of how the \eol paths are implemented, but omit further details, as these are standard. The core of the path is always assigned label $(\up,0)$. As we move away from the path, points are assigned $(\up,\up)$ or $(\up,\down)$. Namely, points to the ``right'' of the path (with respect to the forward direction on the path) are assigned $(\up,\up)$, and points to the ``left'' of the path are assigned $(\up,\down)$. As we move even further away, for points on the ``right'' the label changes from $(\up,\up)$ to $(0,\up)$ and then $(\down,\up)$, and for points on the ``left'' it changes from $(\up,\down)$ to $(0,\down)$ and then $(\down,\down)$. Finally, as we move even further away on the ``right'' the label changes from $(\down,\up)$ to $(\down,0)$ and then $(\down,\down)$. The label $(\down,\down)$ is the ``environment'' label, i.e., the label assigned to points that are away from any path. An important point is that the transitions of labels have to happen slowly enough so that condition 3 of \cref{thm:newbrouwer} is satisfied.

\subsubsection{Snake Embedding}

We now have a 2-dimensional instance of \newbrouwer that satisfies all the desired conditions. The only issue is that the domain is of the form $[m]^2$ where $m$ is exponentially large. Indeed, this is necessary to be able to reduce from \eol in 2 dimensions, since the problem is easy if the width of the grid is bounded by a polynomial.

The next step is to apply the \emph{snake embedding} procedure introduced by Chen, Deng, and Teng~\cite{ChenDT09-Nash}. This procedure takes as input a discrete Brouwer instance on some $d$-dimensional domain $[m_1] \times \dots \times [m_d]$, and outputs a new instance on the $(d+1)$-dimensional domain $[m_1'] \times \dots \times [m_d] \times [c]$, where $c$ is some constant and $m_1'$ is smaller than $m_1$ by some constant fraction. Importantly, any solution of the new instance can be efficiently mapped back to a solution of the original instance. By repeating this a polynomial number of times, one obtains a high-dimensional instance where the width in each dimension is constant.

In our case, the challenge is that we need to perform this procedure while maintaining the conditions 1 to 3. We show how to do this next.

\paragraph{Construction.}
Consider an instance of \newbrouwer $C$ defined on some $d$-dimensional domain $[m_1] \times \dots \times [m_d]$ and that satisfies conditions 1, 2, and 3.
Without loss of generality, we assume that the first dimension is the one we want to shrink. Furthermore, we assume that $m_1$ is even. If this is not the case, it can be made even by a careful padding construction; we omit the details. We only apply the shrinking operation to a dimension of width greater than $40$.

The new instance $C'$ will be defined on the $(d+1)$-dimensional domain $[17] \times [m_1'] \times [m_2] \times \cdot \times [m_d]$, where $m_1' := m_1/2 + 10$. Note that the new dimension has been added in $0$th position, for convenience.

Consider the 2-dimensional domain $[17] \times [m_1']$. In the following description, the first coordinate is vertical, and the second coordinate is horizontal. We will embed the original instance in the line $L$, which is defined as follows. $L$ starts at $(3,1)$, moves to the right until it reaches point $(3, m_1/2 + 7)$, then moves up to point $(9,m_1/2 + 7)$. The line then moves left until it reaches point $(9,4)$, before moving up to point $(15, 4)$. Finally, the line moves to the right until it reaches point $(15, m_1/2 + 10)$.

\begin{figure}[t]
\centering
{
\begin{tikzpicture}[x=0.30cm,y=0.27cm,>=stealth]
\draw[thin] (1,1) rectangle (34,17);
\foreach \r in {-2,-1,1,2} {
  \draw[densely dashed,line width=0.55pt]
    (1,{3+\r}) -- ({31-\r},{3+\r}) -- ({31-\r},{9-\r})
    -- ({4-\r},{9-\r}) -- ({4-\r},{15+\r}) -- (34,{15+\r});
}
\draw[very thick,->] (1,3) -- (31,3) -- (31,9) -- (4,9) -- (4,15) -- (34,15);
\node[anchor=west,fill=white,inner sep=1pt] at (10,1) {$L_2^\up$};
\node[anchor=west,fill=white,inner sep=1pt] at (17,2) {$L_1^\up$};
\node[anchor=west,fill=white,inner sep=1pt] at (23,3) {$L$};
\node[anchor=west,fill=white,inner sep=1pt] at (17,4) {$L_1^\down$};
\node[anchor=west,fill=white,inner sep=1pt] at (10,5) {$L_2^\down$};
\node[below] at (1,0.5) {$1$};
\node[below] at (24,0.5) {$m_1/2$};
\node[below] at (34,0.5) {$m_1/2+10$};
\node[left] at (0.5,1) {$1$};
\node[left] at (0.5,9) {$9$};
\node[left] at (0.5,17) {$17$};
\node[below] at (17,-1) {$p_1$};
\node[rotate=90] at (-3,9) {$p_0$};
\end{tikzpicture}
}
\caption{The five lines in the snake embedding.
The solid directed line is $L$. The four surrounding lines carry copies of the original labels as described in the construction.
The first and last horizontal portions carry the two halves of the original instance. The intervening portions connect them in a careful manner.}
\label{fig:snake}
\end{figure}
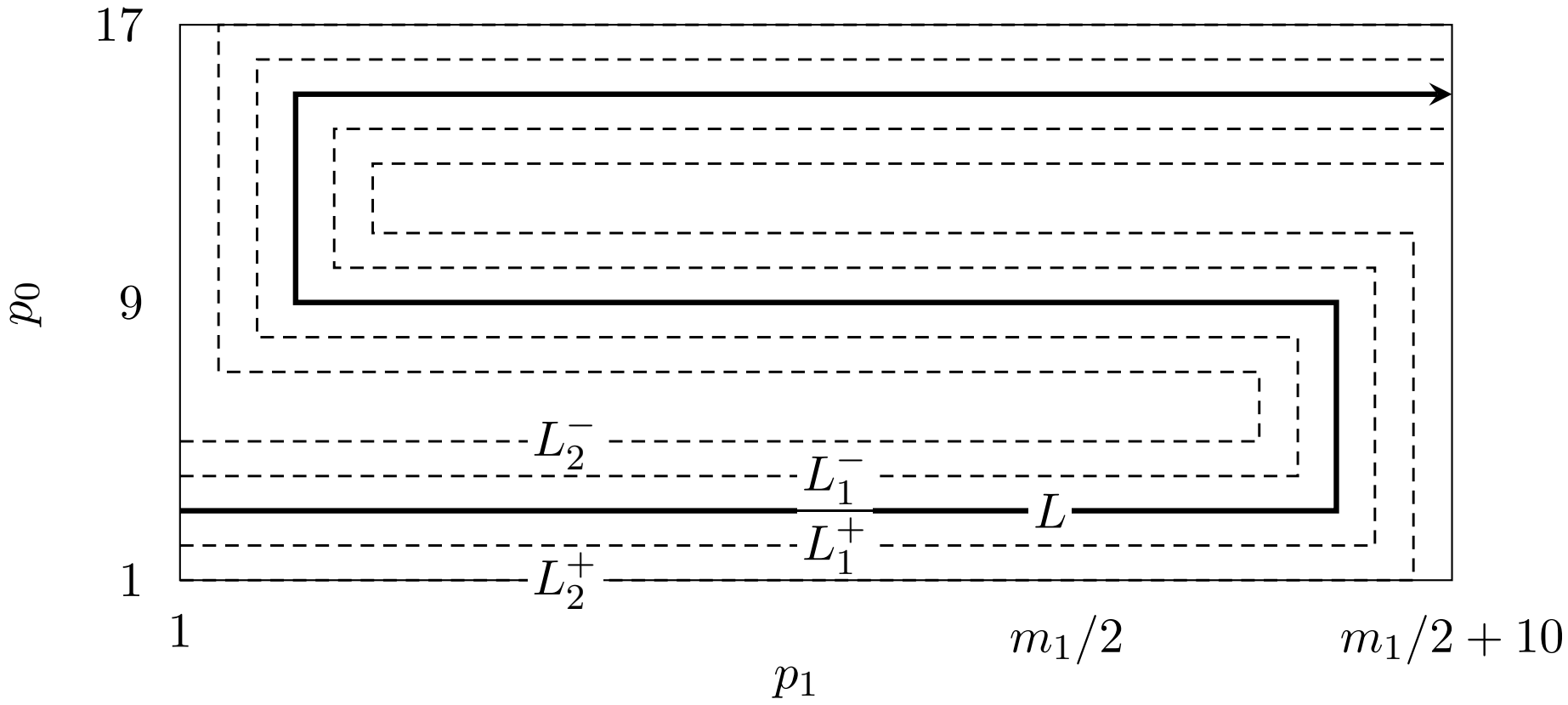

Unlike in the original construction by Chen et al.~\cite{ChenDT09-Nash}, we need to embed multiple copies of the original instance, instead of just one. For this reason, we introduce four additional lines. Lines $L_1^\up$ and $L_1^\down$ travel alongside line $L$, once on each side. Additional lines $L_2^\up$ and $L_2^\down$ travel further outside alongside $L_1^\up$ and $L_1^\down$, respectively. See the illustration in \cref{fig:snake}.

We define the new instance $C'$ as follows. Consider any point $p=(p_0,p_1,\dots,p_d) \in [17] \times [m_1/2 + 10] \times ([m_2] \times \dots \times [m_d])$. We first describe $C'_0$, which gives the label of the newly introduced dimension.
\begin{itemize}
    \item $C_0'(p) = 0$, if $(p_0,p_1)$ lies on line $L$
    \item $C_0'(p) = \down$, if $(p_0,p_1)$ lies to the left of line $L$
    \item $C_0'(p) = \up$, if $(p_0,p_1)$ lies to the right of line $L$
\end{itemize}
In other words, we have $C_0'(p) = \down$ whenever $(p_0,p_1)$ lies on line $L_1^\down$ or line $L_2^\down$, or when $(p_0,p_1) \in ([6,17] \times \{1\}) \cup (\{6\} \times [1,m_1/2+4])$. Similarly, we have $C_0'(p) = \up$ whenever $(p_0,p_1)$ lies on line $L_1^\up$ or line $L_2^\up$, or when $(p_0,p_1) \in ([1,12] \times \{m_1/2+10\}) \cup (\{12\} \times [7, m_1/2+10])$.

Next, we describe $C'_i$ for any $i \in [d]$.
\begin{itemize}
    \item If $(p_0,p_1)$ does not lie on any of the five lines defined above, then we set $C'_i(p) = 0$.
    \item If $p_0 \in \{1,2,3,4,5\}$ and $p_1 \in [1,m_1/2]$, then set $C_i'(p) = C_i(p_1, p_2, \dots, p_d)$.
    \item If $p_0 \in \{13,14,15,16,17\}$ and $p_1 \in [11,m_1/2+10]$, then set $C_i'(p) = C_i(p_1 - 10 + m_1/2,\allowbreak p_2, \dots, p_d)$.
    \item If none of the cases above applies, then let $\ell := C_i(m_1/2, p_2, \dots, p_d)$ and $r := C_i(m_1/2 + 1, p_2, \dots, p_d)$
    \begin{itemize}
        \item If $\ell = \up$ or $r = \up$, then set $C_i'(p) = \up$.
        \item If $\ell = \down$ or $r = \down$, then set $C_i'(p) = \down$.
        \item Otherwise, i.e., when $\ell = r = 0$, set $C_i'(p) = 0$.
    \end{itemize}
\end{itemize}
Note that in the last case, it cannot be that $\ell = \up$ and $r = \down$ (or vice-versa), since the two labels come from adjacent points in the original instance.

\paragraph{Boundary conditions.}
It is straightforward to check that $C_0'$ satisfies the boundary conditions.
For $i > 1$, $C_i'$ satisfies the boundary conditions, since the $i$th label of any point $p$ is either set to $0$, or it is set to the label according to $C_i$ of a point with the same coordinate $p_i$. Furthermore, $C_1'$ also satisfies the boundary conditions. If $p_1 = 1$, then $C_1'(p)$ is either set to $0$ or to the label according to $C_1$ of a point with $1$st coordinate $1$. If $p_1 = m_1/2 + 10$, then $C_1'(p)$ is either set to $0$ or to the label according to $C_1$ of a point with $1$st coordinate $p_1 - 10 + m_1/2 = m_1$. In particular, note that we never end up in the fourth case above, since any point $p$ with $p_1 \in \{1, m_1/2+10\}$ falls into one of the first three cases.

\paragraph{No contact between $\up$ and $\down$.}
It is straightforward to check that in $C_0'$, $\up$ never touches $\down$ (since they are separated by $L$).
Next, we argue that for each $i \in [d]$, $\up$ and $\down$ are never adjacent in $C_i'$. This follows from the fact that the construction satisfies the following property: for any $p, q$ with $\|p-q\|_\infty \leq 1$, we have either $C_i'(p) = 0$, or $C_i'(q) = 0$, or $p$ and $q$ obtained their labels from two adjacent (or identical) points in the original domain.

\paragraph{Condition 3.}
Clearly, any point $p$ that does not lie on any of the five lines satisfies condition 3(a) thanks to $C_0'$. Similarly, any point lying on line $L_2^\up$ or $L_2^\down$ also satisfies condition 3(a) thanks to $C_0'$.

Now consider any point $p$ such that $(p_0,p_1)$ lies on the middle portion of line $L$, i.e., neither on the first portion where $(p_0, p_1) \in \{3\} \times [1,m_1/2]$, nor on the last portion where $(p_0,p_1) \in \{15\} \times [11,m_1/2+10]$. In that case, the labels of $p$ under $C'$ are determined by the labels of the points $p^\ell = (m_1/2,p_2, \dots,p_d)$ and $p^r = (m_1/2+1,p_2,\dots, p_d)$ under $C$. If $p^\ell$ or $p^r$ satisfies condition 3(a) with respect to $C$, then $p$ satisfies condition 3(a) with respect to $C'$ (where we also use the fact that $L$ is surrounded by lines $L_1^\up$ and $L_1^\down$ that essentially copy the labels from $L$). If, on the other hand, both $p^\ell$ and $p^r$ satisfy condition 3(b) with respect to $C$, then we distinguish between three cases: (i) $(p_0, p_1) = (3,m_1/2+1)$, (ii) $(p_0, p_1) = (15,10)$, and (iii) neither of the first two cases. For case (iii), the existence of a solution (with respect to $C$) at distance at most one from $p^\ell$, together with condition 2, implies that $p$ satisfies condition 3(a) thanks to $C_1'$. For case (i), if the solution $q$ (with respect to $C$) lying at distance at most one from $p^\ell$ has $q_1 \in \{m_1/2-1,m_1/2+1\}$, then a similar argument to case (iii) yields that $p$ satisfies condition 3(a) thanks to $C_1'$. If the solution $q$ has $q_1 = m_1/2 = p_1-1$, then the point $(3,q)$ is a solution of $C'$ lying at distance at most one from $p$, and thus $p$ satisfies condition 3(b). Case (ii) is symmetric to case (i).

For any point $p$ lying on the first portion of $L$, i.e., such that $(p_0, p_1) \in \{3\} \times [1,m_1/2]$, it is easy to see that if $(p_1,p_2,\dots,p_d)$ satisfied condition 3(a) in $C$, then $p$ satisfies condition 3(a) in $C'$, thanks to the fact that $L_1^\down$ and $L_1^\up$ copy the labels from $L$. Note that this holds even if $p_1 = m_1/2$, because of the way in which the labels are defined on the middle portion of $L$. On the other hand, if $(p_1,p_2,\dots,p_d)$ satisfied condition 3(b) in $C$, and additionally $p_1 < m_1/2$, then $p$ satisfies condition 3(b) in $C'$. If $p_1 = m_1/2$, then let $q$ denote the solution with respect to $C$ that lies at distance at most one from $(p_1,p_2,\dots,p_d)$ (by condition 3(b)). If $q_1 \in \{m_1/2-1,m_1/2\}$, then $p$ is adjacent to the solution $(3,q)$ of $C'$ and thus satisfies condition 3(b) with respect to $C'$. If $q_1 = m_1/2+1$, then $p$ satisfies condition 3(a), by similar arguments to the ones used earlier. By a symmetric argument it can also be shown that any point $p$ lying in the last portion of $L$ must satisfy condition 3(a) or 3(b). Thus, any point lying on $L$ satisfies condition 3. Very similar arguments also show that any point lying on $L_1^\down$ or $L_1^\up$ must also satisfy condition 3(a) or 3(b). Here we crucially use the fact that $L_1^\down$ (resp.\ $L_1^\up$) is surrounded by $L_2^\down$ (resp.\ $L_2^\up$) and $L$ which essentially copy the labels from $L_1^\down$ (resp.\ $L_1^\up$).

\paragraph{Conditions 1 and 2.}
It remains to characterize the solutions of the new instance. First of all, recall that $C_0'(p) = 0$ if and only if $(p_0,p_1)$ lies on the line $L$. Next, note that for any point $p$ lying on the middle portion of $L$, $p$ cannot be a solution of $C'$. Indeed, assume that $C_1'(p) = 0$. Then, it must be that $C_1(m_1/2,p_2,\dots,p_d) = 0 = C_1(m_1/2+1,p_2,\dots,p_d)$. Since $C$ satisfies condition 2, it follows that there does not exist a solution of $C$ at distance at most one from $(m_1/2,p_2,\dots,p_d)$. Since $C$ satisfies condition 3, it must be that $(m_1/2,p_2,\dots,p_d)$ satisfies condition 3(a), in particular $C_j(m_1/2,p_2,\dots,p_d) \neq 0$ for some $j$. But this implies that $C_j'(p) \neq 0$.

It follows that solutions are in one-to-one correspondence between $C$ and $C'$. Furthermore, any solution of $C'$ is at distance at least $2$ from the boundary, since this is the case for $C$. Finally, note that the solutions of $C'$ indeed satisfy condition 2. This is due to how $C_0'$ is defined, to the fact that the lines surrounding $L$ copy the labels from $L$, and to how the labels are defined on the middle portion of $L$.

\bigskip

To summarize, the modified snake embedding procedure ensures that conditions 1, 2, and 3 continue to hold. Thus, after a polynomial number of iterations, we obtain a \newbrouwer instance that satisfies the conditions and has constant width. We can ensure that the width is the same in all dimensions by a careful padding construction. This completes the proof of \cref{thm:newbrouwer}.

\subsection{From \newbrouwer to \gcircuit}
\label{sec:newbrouwer2gcircuit}

Consider an instance $(m,d,C)$ of \newbrouwer obtained from the reduction in \cref{thm:newbrouwer}. In particular, $m$ is a constant and the instance satisfies conditions 2 and 3 from that theorem. We will now present a reduction to \gcircuit that will prove \cref{thm:gcircuit-pars}.

\paragraph{The $\indicircuit_i$ circuit.}
For each $i \in [d]$, we construct a Boolean circuit $\indicircuit_i: \{0,1\}^{d(m-1)} \to \{0,1\}^{2+2m}$ that does the following:
\begin{itemize}
    \item The $2+2m$ output bits are labelled $b_\up, b_\down, b_{1,\up \down}, b_{1,\down \up}, \dots, b_{m,\up \down}, b_{m,\down,\up}$.
    \item The input bits are interpreted as representing a $d$-dimensional vector $q \in [m]^d$, where each entry is represented in unary by $m-1$ bits.
    \item If $C_i(q) = \up$, then set $b_\up = 1$ and all other output bits to $0$.
    \item If $C_i(q) = \down$, then set $b_\down = 1$ and all other output bits to $0$.
    \item If $C_i(q) = 0$, $q_i > 1$, and $C_i(q-e_i) = \up$, then set $b_{q_i,\up \down} = 1$ and all other output bits to $0$.
    \item If $C_i(q) = 0$, $q_i > 1$, and $C_i(q-e_i) = \down$, then set $b_{q_i,\down \up} = 1$ and all other output bits to $0$.
    \item In all other cases, the output of the circuit can be arbitrary.
\end{itemize}
Given $C_i$, we can construct the circuit $\indicircuit_i$ in polynomial time, using gates AND, OR, and NOT. Furthermore, we can ensure that all gates in $\indicircuit_i$ have constant fan-out. We will use the set $T := \{\up, \down, (1,\up \down), (1,\down,\up), \dots, (m,\up \down), (m,\down,\up)\}$ to index over the output bits of the circuit.

\paragraph{Domain.}
We subdivide the interval $[0,1]$ into regions $[0,1/m], [1/m,2/m], \dots, [(m-1)/m,1]$.

For each $i \in [d]$, create a \gcircuit variable $x_i$. For now, there is no gate outputting into $x_i$, but we will add such a gate for each $x_i$ at the end of the construction. At any solution of our \gcircuit instance, $x$ will thus be a point in $[0,1]^d$. We say that $x_i$ lies in a good region if $x_i \in [0,1/m - 1/8m] \cup [(m-1)/m + 1/8m,1] \cup \bigcup_{\ell = 2}^{m-1} [(\ell-1)/m + 1/8m,\ell/m - 1/8m]$.

We abuse notation and refer to variables and their values at a solution by the same symbol. We will assume throughout that $\eps$ is a sufficiently small constant.

\paragraph{Bit extraction.}
The first step is to extract bits. Fix any $i \in [d]$ and consider any $z \in \{1/m, 2/m, \dots, (m-1)/m\}$. Our goal is to extract whether $x_i$ is on the left or the right of $z$, and output this information as a bit (left : 0; right: 1). Since we cannot do this perfectly, we will output multiple bits. When $x_i$ is sufficiently far away from $z$, all these bits will be correct. When $x_i$ is close to $z$, some of those bits will be $0$, some will be $1$, and at most one of the outputs might not even be a bit, i.e., lie in $(0,1)$.

To do this, we first compute $a = \trunc[20m(x_i - z - 1/16m)]$ and $b = \trunc[20m(x_i - z + 1/16m)]$. Since $\eps$ is a sufficiently small constant, at most one of those two values will not lie in $\{0,1\}$. Next, we compute $a_1 = \trunc[10a - 5]$ and $a_2 = \trunc[10a - 7]$. We do the same with $a$'s replaced by $b$'s. Now, at most one out of $a_1, a_2, b_1, b_2$ will not lie in $\{0,1\}$. By repeating this in a tree fashion, we can create as many output bits as needed, while always ensuring that at most one is not a real bit. Furthermore, when $x_i$ lies sufficiently far away from $z$, all the bits will agree and be correct.

In the first step of the construction, we use this idea to obtain variables $p_i^{(k,j)}$, where $k \in [n]$ and $j \in [d]$, for some sufficiently large (polynomial) value of $n$. Here, $p_i^{(k,j)} \in [0,1]^{m-1}$ and the $\ell$th entry corresponds to the $(k,j)$th bit extraction applied to $x_i$ around the $\ell$th element in the set $\{1/m, 2/m, \dots, (m-1)/m\}$.

The following can then be shown by standard arguments. Note that we have made sure in our construction that when $x_i$ lies in a good region, then none of the gates hit a truncation point. We have ensured this by allowing for enough margin.

\begin{claim}\label{clm:bit-extraction}
For every $i \in [d]$, at most one of the extracted variables $p_i^{(k,j)}$, where $k \in [n]$ and $j \in [d]$, will not be a valid bitstring, i.e., not lie in $\{0,1\}^{m-1}$. Furthermore,
\begin{itemize}
    \item If $x_i \in [(\ell-1)/m + 1/8m,\ell/m - 1/8m]$ for some $2 \leq \ell \leq m-1$, then all the extracted variables will be valid bitstrings and encode the value $\ell$. The same holds for the edge cases, but with intervals $[0,1/m - 1/8m]$ and $[(m-1)/m + 1/8m,1]$.
    \item If $x_i \in [\ell/m - 1/8m, \ell/m + 1/8m]$ for some $\ell \in [m-1]$, then all the extracted variables, except possibly one of them, will be valid bitstrings and encode the value $\ell$ or $\ell+1$.
\end{itemize}
Furthermore, in the first case, none of the gates in the bit extraction gadget hit any truncation point.
\end{claim}

\paragraph{Good copies.}
We define the following set
$$G := \{k \in [n]: p_i^{(k,j)} \in \{0,1\}^{m-1} \forall i,j \in [d]\}.$$
By \cref{clm:bit-extraction}, we immediately obtain the following.

\begin{claim}\label{clm:good-set}
We have $|G| \geq n - d$.
\end{claim}

\paragraph{Circuit simulation.}
For each $i \in [d]$ and $k \in [n]$, we simulate the computation of circuit $\indicircuit_i$ on input $(p_1^{(k,i)}, \dots, p_d^{(k,i)})$. The output variables are denoted $r_t^{(k,i)}$, where $t \in T$. For each of the Boolean gates, it is easy to simulate it by a \gcircuit gate. For example, an AND gate with inputs $a$ and $b$, and output $c$, can be obtained by using the gate $c = \trunc[10a + 10b -15]$. Similarly, a NOT gate with input $a$ and output $b$, can be obtained by letting $b = \trunc[5 - 10a]$. Note that the gates are robust with respect to errors due to $\eps$ (as long as, say, $\eps \leq 1$). Furthermore, if the inputs are actual bits (i.e., lie in $\{0,1\}$), then truncation points are not hit. We thus obtain the following.

\begin{claim}\label{clm:circuit}
For any $i \in [d]$ and any $k \in G$, we have that $r^{(k,i)} = \indicircuit_i(p_1^{(k,i)}, \dots, p_d^{(k,i)})$. Furthermore, if $p_1^{(k,i)}, \dots, p_d^{(k,i)} \in \{0,1\}^{m-1}$, then no truncation points are hit in this gadget.
\end{claim}

\paragraph{Sorting.}
Next, for every $i \in [d]$ and $t \in T$, we ``sort'' the variables $r_t^{(1,i)}, \dots, r_t^{(n,i)}$. As observed by Deligkas et al.~\cite{DeligkasFHM24-pure-circuit}, this can be done by using AND and OR gates as sorting gates: when applied to two bits, the AND outputs the smallest of the two, and the OR outputs the largest of the two. Thus, one can implement a sorting network to sort a sequence of bits. We denote the outputs of this sorting gadget by $\hat{r}_t^{(1,i)}, \dots, \hat{r}_t^{(n,i)}$. Because the variables might not always be perfect bits, one gets the weaker statement below; see \cite[Lemma 3.4]{DeligkasFHM24-pure-circuit} for a proof. The proof crucially uses the fact that these gates are implemented in a robust way: the AND gate outputs $0$ even when one input is $0$ and the other is any value in $[0,1]$, and OR satisfies the analogous condition with $1$ instead of $0$.

\begin{claim}\label{clm:sort}
Fix any $i \in [d]$ and $t \in T$. Let $K_0$ and $K_1$ denote the number of zeroes and ones that the sorting gadget for $(i,t)$ gets as input, i.e., $K_b := |\{k \in [n] : r_t^{(k,i)} = b\}|$. Then, the first $K_0$ outputs
of the gadget are zeroes, and the last $K_1$ outputs are ones. Formally, $\hat{r}_t^{(k,i)} = 0$ for all $k \in [K_0]$ and $\hat{r}_t^{(n+1-k,i)} = 1$ for all $k \in [K_1]$.
\end{claim}

Furthermore, since we are using logical gates, we again have that if all inputs are in $\{0,1\}$, then the gates in the sorting gadget do not hit any truncation point.

\paragraph{Selection.}

Next, for every $i \in [d]$ and $t \in T$, we select a subset of variables from the ``sorted'' list $\hat{r}_t^{(1,i)}, \dots, \hat{r}_t^{(n,i)}$. Let $L$ be a sufficiently large constant, but such that $n \geq 2d(L+1)$. We will select $L$ variables and denote them by $s_t^{(1,i)}, \dots, s_t^{(L,i)}$. Recall that by \cref{clm:good-set} we have $|G| \geq n-d$. As a result, by the definition of $G$ and by \cref{clm:circuit} and \cref{clm:sort}, we have that the list $\hat{r}_t^{(1,i)}, \dots, \hat{r}_t^{(n,i)}$ contains at most $d$ elements that are not in $\{0,1\}$, and furthermore they form a contiguous subsequence of the list. We select the $L$ variables out of the list of $n$ variables in an even manner. Namely, we select the variables at positions $\lceil n/(L+1) \rceil, \lceil 2n/(L+1) \rceil, \dots, \lceil Ln/(L+1) \rceil$. Since $n \geq 2d(L+1)$, at most one of the selected variables will not lie in $\{0,1\}$. We thus obtain the following.

\begin{claim}\label{clm:select}
For every $i \in [d]$ and $t \in T$, we have the following:
\begin{enumerate}
    \item If for all $k \in G$, the variables $r_t^{(k,i)}$ are all the same bit value, then all selected variables $s_t^{(1,i)}, \dots, s_t^{(L,i)}$ have that same bit value.
    \item If $|\{k \in [n]: r_t^{(k,i)} = 1\}| \geq (|G|-1)/2$, then at least $L/2$ of the selected variables will have value $1$. Furthermore, at most one of the selected variables will not have value in $\{0,1\}$.
\end{enumerate}
\end{claim}

\paragraph{Feedback.}
Fix any $i \in [d]$. The last step is to use the selected variables to compute a new value for $x_i$ and then to set $x_i$ to have that value (recall that we have not used $x_i$ as an output variable yet).

We start with the current value of $x_i$ and will iteratively update it based on the selected variables. Each of those intermediate values will be stored in intermediate variables. Only at the very end will we set the variable $x_i$. Let $\alpha$ be a sufficiently small constant.

We consider each pair of a $t \in T$ and a $v \in [L]$ in turn, and do the following. Let $a$ denote the variable holding the current value up to this turn. The new variable will be called $b$ and we set it as follows:
\begin{itemize}
    \item If $t = \up$, then set $b = \trunc[a + \alpha \cdot s_t^{(v,i)}]$.
    \item If $t = \down$, then set $b = \trunc[a - \alpha \cdot s_t^{(v,i)}]$.
\end{itemize}
If $t = (\ell,\up \down)$, then we first compute $a_1 = \trunc[x_i + (s_t^{(v,i)} - 1) \cdot 100]$ and $a_2 = \trunc[(\ell-1/2)/m + (s_t^{(v,i)} - 1) \cdot 100]$. Then we set $b' = \trunc[a - \alpha \cdot a_1]$ and finally $b = \trunc[b' + \alpha \cdot a_2]$. If $t = (\ell,\down \up)$, then the only difference is that at the end we instead set $b' = \trunc[a + \alpha \cdot a_1]$ and then $b = \trunc[b' - \alpha \cdot a_2]$.

The effect of this procedure is that all the feedback is incorporated into the final output value. By picking $\alpha$ small enough, but large compared to $\eps$, we can ensure that the error due to $\eps$ does not alter the result by much. Here it is important that the number of pairs of a $t \in T$ and a $v \in [L]$ is constant. Thus, the errors can be managed by picking $\eps$ as a small enough constant.

Let us now give specific values to the parameters appearing in the reduction. We set $L = 64m$ and $n = 4(d+1)(L+1)$; note that this ensures that $n \geq 2d(L+1)$, which we used earlier. The number of gates used in the feedback gadget is upper bounded by $H := (8m+2)L + 1$. We pick $\alpha = 1/64mH$ and $\varepsilon = \min\{1/100, \alpha/64mH\}$.

Consider any $k \in [n]$, $i \in [d]$, and $t \in T$. We will say that ``$(k,i)$ outputs $t$'' if $r_t^{(k,i)} = 1$ and $r_{t'}^{(k,i)} = 0$ for $t' \in T \setminus \{t\}$. We have the following.

\begin{claim}\label{clm:feedback}
For every $i \in [d]$, none of the following can occur:
\begin{enumerate}
    \item For all $k \in G$, $(k,i)$ outputs $\up$.
    \item For all $k \in G$, $(k,i)$ outputs $\down$.
    \item $x_i \in [\ell/m - 1/8m, \ell/m + 1/8m]$ for some $\ell \in [m-1]$ and one of the following happens
    \begin{itemize}
        \item for all $k \in G$, $(k,i)$ outputs $\up$ or $(\ell+1,\up \down)$
        \item for all $k \in G$, $(k,i)$ outputs $\up$ or $(\ell,\down \up)$
        \item for all $k \in G$, $(k,i)$ outputs $\down$ or $(\ell+1,\down \up)$
        \item for all $k \in G$, $(k,i)$ outputs $\down$ or $(\ell,\up \down)$
    \end{itemize}
\end{enumerate}
Furthermore, if $x_i \in [(\ell-1)/m + 1/8m,\ell/m - 1/8m]$ for some $2 \leq \ell \leq m-1$, and all $k \in [n]$ output $(\ell,\up \down)$, or they all output $(\ell,\down \up)$, then $x_i = (\ell-1/2)/m$ at any exact solution of the \gcircuit instance. In that case, the feedback gadget does not hit any truncation points.
\end{claim}

\begin{proof}
First of all, note that since $|G| \geq n-d$, we can pick $n$ sufficiently large such that the vast majority of $k \in [n]$ lie in $G$. As a result, the feedback is not going to be impacted in any significant way by what happens for $k \in [n] \setminus G$. We will thus focus on $k \in G$.

If for all $k \in G$, $(k,i)$ outputs $\up$, then the feedback to $x_i$ will be overwhelmingly positive and force $x_i = 1$. However, when we are close to that boundary, we cannot see $\up$ by the boundary conditions of \newbrouwer, so this is impossible. The analogous argument also shows that item 2 is impossible.

Consider the third item and assume that we are in the case where for all $k \in G$, $(k,i)$ outputs $\up$ or $(\ell+1,\up \down)$. For any $k \in G$ that outputs $\up$ the feedback to $x_i$ will be positive. The remaining $k \in G$ must output $(\ell+1,\up \down)$. In that case, the feedback will be close to $\alpha ((\ell+1/2)/m - x_i)$. Since $x_i \leq \ell/m + 1/8m$, this quantity is at least $\alpha 3/8m$. This means that for all $k \in G$, $x_i$ gets positive feedback and is ``pushed'' to increase. Thus, $x$ cannot be a solution. A very similar argument also applies to the other three cases.

Finally, consider the case where $x_i \in [(\ell-1)/m + 1/8m,\ell/m - 1/8m]$ for some $2 \leq \ell \leq m-1$, and all $k \in [n]$ output $(\ell,\up \down)$. Since we are now assuming that $\eps = 0$, the feedback will be exactly $\alpha ((\ell-1/2)/m - x_i)$ from all $k$. As a result, for $x$ to be a solution, it must be that $(\ell-1/2)/m - x_i = 0$, which yields $x_i = (\ell-1/2)/m$ as desired. Furthermore, by construction, the gadget does not hit any truncation points.
\end{proof}

Finally, we can prove the following.

\begin{claim}
With $\eps$ set to a sufficiently small constant as above, we have that in any solution of the \gcircuit instance, $x_i \in [(q_i-1)/m + 1/8m,q_i/m - 1/8m]$ for all $i \in [d]$, where $q \in [m]^d$ satisfies $C_i(q) = 0$ for all $i \in [d]$. If we set $\eps$ to zero, then in any solution of the \gcircuit instance, $x_i = (q_i-1/2)/m$ for all $i \in [d]$, where $q \in [m]^d$ satisfies $C_i(q) = 0$ for all $i \in [d]$. Furthermore, for any $x$ of that form, there exists a unique way to set the other variables of the \gcircuit instance such that we obtain an exact solution.
\end{claim}

\begin{proof}
First of all, consider the setting where $\eps$ is set to some sufficiently small constant as specified above. Consider any solution of the \gcircuit instance and fix some $i \in [d]$. For any $q \in [m]^d$, let
$$K(q) := \prod_{j=1}^d [(q_j-1)/m,q_j/m].$$

By construction, $x$ must lie within distance at most $1/8m$ of some cube $K(q)$ with $C_i(q) = 0$. Indeed, if that is not the case, there must exist $\ell \in \{\up, \down\}$ such that for all $k \in G$, $(i,k)$ will output $\ell$. By \cref{clm:feedback}, this is not possible.

Now, $q$ cannot satisfy condition 3(a) of \newbrouwer. Assume that it does. Then $K(q)$ and all cubes adjacent to $K(q)$ have the same label $\ell \in \{\up, \down\}$. Then, for all $k \in G$, $(i,k)$ will output $\ell$. By the first two points in \cref{clm:feedback}, this is impossible.

As a result, $q$ must satisfy condition 3(b) of \newbrouwer. This implies that $q$ lies at distance at least one from the boundary of the \newbrouwer instance. Furthermore, since condition 3(b) mandates that $q$ lies at distance at most one from a solution, and, by condition 2, the neighbourhood of any solution has a very nice structure, we obtain that $q$ also has a neighbourhood with a nice structure. Namely, since we also know that $C_i(q) = 0$, it must be that for all $q'$ with $\|q'-q\|_\infty \leq 1$ we have
\begin{itemize}
            \item $C_i(q') = \up$ if $q'_i = q_i-1$
            \item $C_i(q') = 0$ if $q'_i = q_i$
            \item $C_i(q') = \down$ if $q'_i = q_i+1$
\end{itemize}
It is also possible that $\up$ and $\down$ are swapped in the above, but we will only consider the case as written above, since everything is symmetric.

Recall that we have $x_i \in [(q_i-1)/m - 1/8m,q_i/m + 1/8m]$. Assume that $x_i \in [(q_i-1)/m - 1/8m,(q_i-1)/m + 1/8m]$. Then, for all $k \in G$, we have that $(k,i)$ outputs $\up$ or $(q_i,\up \down)$. However, by item 3 in \cref{clm:feedback}, this is impossible. Similarly, we can also show that $x_i \in [q_i/m - 1/8m,q_i/m + 1/8m]$ is not possible.

As a result, we have shown that there exists $q \in [m]^d$ such that $x_i \in [(q_i-1)/m + 1/8m,q_i/m - 1/8m]$ and $C_i(q) = 0$ for all $i \in [d]$. This already shows the first part of the claim.

Now, if we set $\eps = 0$, then all of the above still holds. In addition, by \cref{clm:feedback}, we obtain that $x_i = (q_i-1/2)/m$ for all $i \in [d]$, as desired. Finally, it is easy to see that for any $x$ of that form, the feedback gadget will output $x$ and thus all variables of the \gcircuit instance are fixed in a unique way and we have a solution.
\end{proof}

To complete the proof of \cref{thm:gcircuit-pars}, we observe the following:
\begin{itemize}
    \item When $\eps = 0$, we have ensured that none of the \gcircuit gates hits a truncation point.
    \item Every variable is used as an input by at most a constant number of gates.
    \item All the coefficients used in gates are bounded by some sufficiently large constant.
\end{itemize}

\section{\gcircuit to \polymat} \label{sec:circuit2poly}
In this section, we study parsimonious reductions from \gcircuit to \bipolymat.
First, we show that the \gcircuit problem with properties stated in \cref{thm:gcircuit-pars} and with an error parameter $\eps$ can be reduced to the $\delta$-NE-\bipolymat problem for a $\delta$ that is proportional to $\eps^2$.
Crucial in this reduction is the assumption that the \gcircuit problem avoids truncation points at every exact solution (\cref{thm:gcircuit-pars} \eqref{thm:gcircuit-pars:avoid-truncation}).
Then we ask whether a reduction is possible without using \cref{thm:gcircuit-pars} property \eqref{thm:gcircuit-pars:avoid-truncation}.
We answer this affirmatively for $3$-colourable \polymat by constructing a polymatrix game that can implement a truncation operation while maintaining uniqueness of NE at the truncation point.
However, we show that such a construction is not possible for \bipolymat: there are no bipartite polymatrix subgames that can implement a truncation operation while maintaining uniqueness of NE for every fixed input, including at the truncation points (\cref{lm:unique-affine}).
Hence, \cref{thm:gcircuit-pars} \eqref{thm:gcircuit-pars:avoid-truncation} is essential for a parsimonious reduction to \bipolymat, and in particular, for a reduction from $\ueol$ to $\ubipolymat$ via $\ugcircuit$, using known techniques.

\subsection{\gcircuit to \bipolymat}

We reduce \gcircuit with properties stated in \cref{thm:gcircuit-pars} to \bipolymat{}, initially using unnormalised payoffs.

\begin{theorem} \label{thm:bipolymat-pars}
\gcircuit with error parameter $\eps \in [0, 1]$ and properties stated in \cref{thm:gcircuit-pars} can be reduced to $\delta$-WSNE-\bipolymat with approximation parameter $\delta = \min\{ \eps, 0.99 \}$. Additionally, the reduction has the following properties:
\begin{enumerate}
    \item \label{thm:bipolymat-pars:bijection}
    There is a bijection between exact solutions of the \gcircuit instance and exact solutions of the \bipolymat instance (i.e., replacing $\eps$ and $\delta$ by $0$).

    \item \label{thm:bipolymat-pars:degree}
    The \bipolymat instance has a constant degree.
    
    \item \label{thm:bipolymat-pars:bound}
    The magnitudes of all entries in the payoff matrices of the \bipolymat instance are bounded by a constant.
\end{enumerate}
\end{theorem}

\begin{proof}
The reduction constructs a \bipolymat instance with small subgames that exactly simulate the gates of the \gcircuit instance.

Let us fix an arbitrary instance of \gcircuit with properties stated in \cref{thm:gcircuit-pars}.
We use the same notation used while defining \gcircuit in \cref{def:gcircuit}.
$V$ is the set of nodes and $T$ is the set of gates.
We reduce this to an instance of \bipolymat with $|V| + |T|$ players.
The first $|V|$ players correspond one-to-one to the nodes $V$, hence we also identify these players as $v \in V$.
The remaining $|T|$ players correspond one-to-one to the gates $T$, hence we also identify these players as $\tau \in T$.
Each player has two actions.

We now describe the game's payoffs.
For every gate $\tau = (u, v, w, a, b, c) \in T$, we have interaction between the players $u$, $v$, $w$, and $\tau$ as described next.
In the circuit, $u$ and $v$ are input nodes and $w \notin \{ u, v \}$ is the output node.
In the game, we similarly call $u$ and $v$ input players and $w$ the output player.
The player $\tau$ is an auxiliary player that helps implement the gate's logic.
If $u=v$, there is just one input player and we add the two payoff matrices for player $\tau$ against it.

In the circuit, the gate is supposed to work as follows
\[
    \val{w} = \trunc[a \cdot \val{u} + b \cdot \val{v} + c \pm \eps],
\]
where $\valonly : V \to [0, 1]$ is the solution to the \gcircuit instance, $\trunc$ does truncation in the interval $[0, 1]$, and $\eps$ is the error parameter.
We now describe the game's payoffs corresponding to this gate.
The input players $u$ and $v$ have zero payoffs at this gate, i.e., $A^{uv} = A^{uw} = A^{u\tau} = A^{vu} = A^{vw} = A^{v\tau} = 0$ (they may have non-zero payoffs at the gates where they are the output players).
The auxiliary player $\tau$ and the output player $w$ have payoffs
\begin{align*}
    A^{\tau u} &=
        \begin{pmatrix}
            a + c & c\\
            0 & 0
        \end{pmatrix},
    \quad
    A^{\tau v} =
        \begin{pmatrix}
            b & 0\\
            0 & 0
        \end{pmatrix},
    \quad
    A^{\tau w} =
        \begin{pmatrix}
            -1 & 0\\
            0 & 0
        \end{pmatrix},
    \\
    A^{w \tau} &=
        \begin{pmatrix}
            1 & 0\\
            0 & 1
        \end{pmatrix},
    \quad
    A^{w u} = A^{w v} = 0.
\end{align*}
The payoffs corresponding to all gates in $T$ are defined analogously. If two players do not interact through a gate, the payoffs between them are zero.

\paragraph{Analysis.}
For a player $s \in V \cup T$, let $p_s \in [0, 1]$ denote the probability that player $s$ plays the first action; the probability for the second action is $1-p_s$. We denote the strategy profile as $p = (p_s)_{s \in V \cup T}$. Fixing the strategy profile $p$, let $\theta_s$ denote the difference between the expected utility of the first action and the second action for player $s$.
To get the solution of the \gcircuit instance, we simply set $\val{v} = p_v$ for $v \in V$. Notice that by definition $\val{v} = p_v \in [0, 1]$, as required.

Let us first prove that if $p$ is a $\delta$-WSNE of the polymatrix game, then $\valonly$ is a solution to the circuit with error at most $\epsilon$, where $\delta = \min\{ \eps, 0.99 \}$. Note that $\eps \in [0, 1]$, and $\delta \le \eps$ and $\delta < 1$.
Fix a gate $\tau = (u, v, w, a, b, c) \in T$.
Decoding the truncation operation $\trunc$,
at the $\delta$-WSNE $p$, we need to show that
$|p_w - (a p_u + b p_v + c)| \le \eps$ if $(a p_u + b p_v + c) \in [-\eps, 1 + \eps]$,
$p_w = 0$ if $(a p_u + b p_v + c) < -\eps$, and
$p_w = 1$ if $(a p_u + b p_v + c) > 1 + \eps$. It is trivial to check that these inequalities become stronger for a smaller $\eps$, so it is sufficient to prove them for $\delta$ instead of $\eps$ as $\delta \le \eps$.
\begin{itemize}
    \item Output player $w$. The utility for playing the first action is $p_\tau$ and the second action is $1 - p_{\tau}$. So, $\theta_w = p_\tau - (1 - p_\tau) = 2 p_\tau - 1$. As $p$ is a $\delta$-WSNE, we get the following constraints
    \begin{align}
        \theta_w &= 2 p_\tau - 1 > \delta \implies p_w = 1, \nonumber \\
        \theta_w &= 2 p_\tau - 1 \in [-\delta, \delta] \implies p_w \in [0, 1],  \label{eq:bipolymat-pars:w} \\
        \theta_w &= 2 p_\tau - 1 < -\delta \implies p_w = 0. \nonumber
    \end{align}

    \item Auxiliary player $\tau$. The utility for playing the first action is $a p_u + b p_v + c - p_w$ and the second action is $0$. So, $\theta_\tau = a p_u + b p_v + c - p_w$. Again, as $p$ is a $\delta$-WSNE, we get the following constraints
    \begin{align}
        \theta_\tau &= a p_u + b p_v + c - p_w > \delta \implies p_\tau = 1, \nonumber \\
        \theta_\tau &= a p_u + b p_v + c - p_w \in [-\delta, \delta] \implies p_\tau \in [0, 1],  \label{eq:bipolymat-pars:tau} \\
        \theta_\tau &= a p_u + b p_v + c - p_w < -\delta \implies p_\tau = 0. \nonumber
    \end{align}
\end{itemize}
Let $z = a p_u + b p_v + c$. We do a case analysis on the value of $z$.
\begin{itemize}
    \item $z < -\delta$. As $p_w \ge 0$, therefore $\theta_\tau = z - p_w < -\delta \implies p_\tau = 0$, which implies $\theta_w = 2 p_\tau - 1 = -1 < -\delta \implies p_w = 0$, as required.

    \item $z \in [-\delta, 1 + \delta]$. We claim that $|z - p_w| \le \delta$.

    If $\theta_\tau = z - p_w > \delta \implies p_\tau = 1$, which implies $\theta_w = 2 p_\tau - 1 = 1 > \delta \implies p_w = 1$. On the other hand, as $z \le 1 + \delta$ and $z - p_w > \delta$, we have $p_w < z - \delta \le 1$. Contradiction.

    If $\theta_\tau = z - p_w < -\delta \implies p_\tau = 0$, which implies $\theta_w = 2 p_\tau - 1 = -1 < -\delta \implies p_w = 0$. On the other hand, as $z \ge -\delta$ and $z - p_w < -\delta$, we have $p_w > z + \delta \ge 0$. Contradiction.

    \item $z > 1 + \delta$. As $p_w \le 1$, therefore $\theta_\tau = z - p_w > \delta \implies p_\tau = 1$, which implies $\theta_w = 2 p_\tau - 1 = 1 > \delta \implies p_w = 1$, as required.
\end{itemize}
Hence, we have shown that any $\delta$-WSNE of the polymatrix game encodes a solution of the circuit with error at most $\delta \le \epsilon$.
Notice that, by construction, the auxiliary players corresponding to $T$ interact only with the input and output players corresponding to $V$, and vice versa, so the polymatrix game is bipartite.

We now prove the additional properties \eqref{thm:bipolymat-pars:bijection}--\eqref{thm:bipolymat-pars:bound} stated in the theorem.
Properties \eqref{thm:bipolymat-pars:degree} and \eqref{thm:bipolymat-pars:bound} are quite direct from our construction.
From \cref{thm:gcircuit-pars} \eqref{thm:gcircuit-pars:degree}, we know that every node in $V$ is the output of exactly one gate and the input for at most a constant number of gates. Hence, in our constructed game, every player in $V$ has an in-degree of $1$ and a constant out-degree. On the other hand, every player in $T$ is associated with exactly one gate and has degree at most $3$.
So, the constructed polymatrix game has a constant degree, and we have property \eqref{thm:bipolymat-pars:degree}.
From \cref{thm:gcircuit-pars} \eqref{thm:gcircuit-pars:bound}, we know that there exists a constant $C > 0$ such that for any gate $(u, v, w, a, b, c) \in T$, $\max\{ |a|, |b|, |c| \} \le C$. In our constructed game, the payoff matrices only used values in $\{0,1,-1,a+c,b,c,a+b+c\}$ with magnitude at most the constant $\max\{1,3C\}$, and we have property \eqref{thm:bipolymat-pars:bound}.

Let us now assume that $\eps = \delta = 0$ and show a bijection between the exact solutions of the circuit and the NEs of the constructed game (property \eqref{thm:bipolymat-pars:bijection}).
If we set $\delta = 0$, for any gate $\tau = (u, v, w, a, b, c) \in T$, our analysis earlier already shows that $p_w = \trunc[a p_u + b p_v + c]$. We also know that $\val{v} = p_v$ for all $v \in V$, therefore $\valonly$ and $(p_v)_{v \in V}$ map exactly. Essentially, the game exactly simulates the circuit and the $(p_v)_{v \in V}$ part of an NE maps exactly with an exact solution $\valonly$ of the circuit.
However, this does not prove that there can't be multiple $(p_\tau)_{\tau \in T}$ values that are consistent with the same $(p_v)_{v \in V}$ in an NE. We prove this below.

Let $z = a p_u + b p_v + c$ as before. As $\delta = 0$, constraints in \eqref{eq:bipolymat-pars:w} and \eqref{eq:bipolymat-pars:tau} simplify to
\begin{align*}
    \theta_w &= 2 p_\tau - 1 > 0 \implies p_w = 1,
    & \theta_\tau &= z - p_w > 0 \implies p_\tau = 1,\\
    \theta_w &= 2 p_\tau - 1 = 0 \implies p_w \in [0, 1],
    & \theta_\tau &= z - p_w = 0 \implies p_\tau \in [0, 1], \\
    \theta_w &= 2 p_\tau - 1 < 0 \implies p_w = 0,
    & \theta_\tau &= z - p_w < 0 \implies p_\tau = 0.
\end{align*}
We again do a case analysis on the value of $z$. Notice that $z \notin \{0, 1\}$ as per \cref{thm:gcircuit-pars} \eqref{thm:gcircuit-pars:avoid-truncation}.
\begin{itemize}
    \item $z < 0$. As $p_w \ge 0$, therefore $\theta_\tau = z - p_w < 0 \implies p_\tau = 0$, hence $p_\tau$ is unique given $z$.

    \item $z \in (0, 1)$. We know that $p_w = z$ from our earlier analysis. As $p_w = z \in (0, 1)$, we must have $\theta_w = 0 \implies 2 p_\tau - 1 = 0 \implies p_\tau = 1/2$, hence $p_\tau$ is unique given $z$.
    \item $z > 1$. As $p_w \le 1$, therefore $\theta_\tau = z - p_w > 0 \implies p_\tau = 1$, hence $p_\tau$ is unique given $z$.
\end{itemize}
Therefore, we have uniqueness of $p_\tau$ for $z \notin \{0, 1\}$, and we can assume $z \notin \{0, 1\}$ given \cref{thm:gcircuit-pars} \eqref{thm:gcircuit-pars:avoid-truncation}.
Conversely, for an exact circuit solution, set $p_v = \val{v}$ for every node $v$ and set each $p_\tau$ to $0$, $1/2$, or $1$ according to the three cases above.
Every player is then best responding, so each circuit solution corresponds to exactly one NE.
However, observe that if $z = 0$ or $z = 1$ were allowed, we would no longer have uniqueness of $p_\tau$:
If $z = 0$, every $p_\tau \in [0, 1/2]$ would be a valid solution because $\theta_\tau = z - p_w = 0$ and $\theta_w = 2 p_\tau - 1 \le 0$ for any $p_\tau \in [0, 1/2]$ and $p_w = z = 0$. Similarly, if $z = 1$, every $p_\tau \in [1/2, 1]$ would be a valid solution. This underscores the necessity of proving property \eqref{thm:gcircuit-pars:avoid-truncation} in \cref{thm:gcircuit-pars}. This issue is further discussed in \cref{sec:avoid-truncation}.
\end{proof}

The bipartite polymatrix games constructed in \cref{thm:bipolymat-pars} have a constant degree (property \eqref{thm:bipolymat-pars:degree}) and all entries in the payoff matrices are bounded by a constant (property \eqref{thm:bipolymat-pars:bound}). Therefore, all players have payoffs bounded by a constant, and the hardness for $\delta$-WSNE extends to \bipolymat instances with players' payoffs normalised to be in $[0,1]$ with the $\delta$ scaled down only by a constant factor.
This observation also gives the following corollary.
\begin{corollary}
There exists a constant $\delta > 0$ such that $\delta$-WSNE-\ubipolymat with constant degree and with all players having payoffs in $[0,1]$ is \uppad-hard.
\end{corollary}

Using the following lemma by Rubinstein~\cite{Rubinstein18-Nash-inapproximability}, we get a similar hardness result for $\delta$-NE-\ubipolymat.

\begin{lemma}
\cite[Lemma 7.4]{Rubinstein18-Nash-inapproximability}
In a polymatrix game with a constant degree and with payoffs of all players bounded in $[0, 1]$, there exists a constant $C > 0$ such that,
given a $(C\eps^2)$-NE, we can compute an $\eps$-WSNE in polynomial time for sufficiently small $\eps > 0$.
\end{lemma}
\begin{corollary}
There exists a constant $\delta > 0$ such that $\delta$-NE-\ubipolymat with constant degree and with all players having payoffs in $[0,1]$ is \uppad-hard.
\end{corollary}

\subsection{Avoiding Truncation Points and \gcircuit to \polymat} \label{sec:avoid-truncation}

In the proof of \cref{thm:bipolymat-pars} \eqref{thm:bipolymat-pars:bijection}, where we showed a bijection between the exact solutions of the \gcircuit instance and the NEs of the \bipolymat instance (parsimonious reduction), we needed \cref{thm:gcircuit-pars} \eqref{thm:gcircuit-pars:avoid-truncation}.
\cref{thm:gcircuit-pars} \eqref{thm:gcircuit-pars:avoid-truncation} said that every exact solution of the \gcircuit instance avoids hitting truncation points in all its gates.
In the construction used in \cref{thm:bipolymat-pars}, if the inputs of any gate led to hitting one of the truncation points $0$ or $1$, then the auxiliary player in the corresponding subgame encoding the gate had multiple best responses.
Therefore, if any exact solution of the circuit hits the truncation point in any gate, then there would be multiple NEs of the bipartite polymatrix game corresponding to a single solution of the circuit, and we wouldn't have our bijection.
\cref{thm:gcircuit-pars} \eqref{thm:gcircuit-pars:avoid-truncation} helped us avoid this issue, but proving this property \eqref{thm:gcircuit-pars:avoid-truncation} added significant complexity to the analysis of \cref{thm:gcircuit-pars}. A natural question is whether we can provide a different reduction from \gcircuit to \bipolymat that avoids this issue at the truncation points. We partially answer this question as follows:
\begin{itemize}
    \item If we are allowed to relax the bipartite ($2$-colourable) property of the polymatrix game and reduce \gcircuit to $3$-colourable \polymat, we can ensure uniqueness of NE for each fixed input even at the truncation points. See \cref{sec:acco-truncation-3-col}.

    \item If we are restricted to \bipolymat, we give an argument why it is difficult to implement the truncation operation while simultaneously maintaining the uniqueness of NE at all inputs, including at the truncation points. Therefore, we cannot use our current technique of implementing individual gates by subgames of the bipartite polymatrix game in the reduction.
    Note that this technique --- encoding circuit gates using polymatrix subgames --- is the standard approach in the literature for such reductions.
    Further, our result also identifies an obstruction to reducing $3$-colourable \polymat to \bipolymat maintaining bijections between the NEs by such gate-by-gate constructions.
    See \cref{sec:unique-vs-truncation}.
\end{itemize}

\subsubsection[Accommodating Truncation Points Using 3-Colourable Polymatrix]{Accommodating Truncation Points Using $3$-Colourable Polymatrix}  \label{sec:acco-truncation-3-col}

In this section, we implement the \gcircuit gates using $3$-colourable polymatrix games that do not have the non-uniqueness issue at the truncation points $\{0,1\}$ that the bipartite polymatrix implementation of \cref{thm:bipolymat-pars} had. This, in particular, implies that we can do a parsimonious reduction from \gcircuit to \polymat without requiring that the exact solutions of the \gcircuit instances never hit the truncation points.

\begin{lemma}\label{lm:three-colour-pars}
We can prove \cref{thm:bipolymat-pars} for $3$-colourable \polymat instead of \bipolymat without requiring property \eqref{thm:gcircuit-pars:avoid-truncation} of \cref{thm:gcircuit-pars}.
\end{lemma}

\begin{proof}
Let us start by implementing a simple gate $y = \phi(x) = \min\{ 1, \frac{1}{2} + x \}$ uniquely, where $x \in [0, 1]$ is the input and $y \in [\frac{1}{2}, 1]$ is the output.

We have four players, each with two actions.
The four players are called $x$, $y$, $s$, and $t$, where $x$ is the input player, $y$ is the output player, and $s$ and $t$ are two auxiliary players.
Slightly overloading notation, we use $x$, $y$, $s$, and $t$ to also denote the probability that the corresponding player chooses their first action.
We want to implement $y = \min\{ 1, \frac{1}{2} + x \}$ while also maintaining uniqueness for all $x \in [0, 1]$.

Let us now define the players' payoff matrices.
As $x$ is the input player, its payoff does not depend upon the actions of other players in the gate, so we set $A^{xy} = A^{xs} = A^{xt} = 0$.
Let $\theta_z$ denote the difference between the expected utility of the first action and the second action for player $z \in \{ y, s, t \}$. The payoffs are
\begin{align*}
    \text{Player $y$:}& \quad
    A^{yx} = A^{ys} = 0,
    A^{yt} = \begin{pmatrix}
            0 & 1\\
            1 & 0
        \end{pmatrix},
    &&\theta_y = 1 - 2t; \\
    \text{Player $s$:}& \quad
    A^{sx} = 0,
    A^{sy} = \begin{pmatrix}
            0 & 0\\
            0 & 1
        \end{pmatrix},
    A^{st} = \begin{pmatrix}
            0 & 1\\
            1 & 0
        \end{pmatrix},
    &&\theta_s = (1 - 2t) + (y - 1); \\
    \text{Player $t$:}& \quad
    A^{tx} = \begin{pmatrix}
            0 & 0 \\
            1 + \frac{1}{2} & \frac{1}{2}
        \end{pmatrix},
    A^{ty} = \begin{pmatrix}
            1 & 0\\
            0 & 0
        \end{pmatrix},
    A^{ts} = \begin{pmatrix}
            1 & 0\\
            0 & 0
        \end{pmatrix},
    &&\theta_t = y + s - x - \frac{1}{2}.
\end{align*}
The following three claims prove the uniqueness of $y$, $s$, and $t$, and in particular, $y =  \min\{ 1, \frac{1}{2} + x \}$, $s = \max\{ 0, x - \frac{1}{2} \}$, and $t = \frac{1}{2}$ for all $x \in [0, 1]$.
\begin{itemize}
    \item Claim: $t = \frac{1}{2}$. For contradiction, assume $t \neq \frac{1}{2}$.

    If $t < \frac{1}{2}$,
    then $\theta_y = 1 - 2t > 0 \implies y = 1$,
    which further implies $\theta_s = (1 - 2t) + (y - 1) = (1 - 2t) > 0 \implies s = 1$,
    which combined with $x \le 1$ jointly imply $\theta_t = y + s - x - \frac{1}{2} = 2 - x - \frac{1}{2} \ge \frac{1}{2} \implies t = 1$; contradiction.

    If $t > \frac{1}{2}$,
    then $\theta_y = 1 - 2t < 0 \implies y = 0$,
    which further implies $\theta_s = (1 - 2t) + (y - 1) = (1 - 2t) - 1 < 0 \implies s = 0$,
    which combined with $x \ge 0$ jointly imply $\theta_t = y + s - x - \frac{1}{2} = - x - \frac{1}{2} \le -\frac{1}{2} \implies t = 0$; contradiction.

    \item Claim: $y + s = x + \frac{1}{2}$. For contradiction, assume $y + s \neq x + \frac{1}{2}$.

    If $y + s > x + \frac{1}{2}$, then $\theta_t = y + s - x - \frac{1}{2} > 0 \implies t = 1$; contradicts previous claim.

    If $y + s < x + \frac{1}{2}$, then $\theta_t = y + s - x - \frac{1}{2} < 0 \implies t = 0$; contradicts previous claim.

    \item Claim: $y = \min\{ 1, x + \frac{1}{2} \}$, which using the previous claim also implies $s = x + \frac{1}{2} - y = x + \frac{1}{2} - \min\{ 1, x + \frac{1}{2} \} = \max\{ 0, x - \frac{1}{2} \}$.
    For contradiction, assume $y \neq \min\{ 1, x + \frac{1}{2} \}$.

    If $y < \min\{ 1, x + \frac{1}{2} \} \le 1$,
    then $\theta_s = (1 - 2t) + (y - 1) = y - 1 < 0 \implies s = 0$,
    which implies $y + s = y < \min\{ 1, x + \frac{1}{2} \} \le x + \frac{1}{2}$; contradicts previous claim.

    If $y > \min\{ 1, x + \frac{1}{2} \}$,
    as $y \le 1$, therefore $\min\{ 1, x + \frac{1}{2} \} < 1 \implies \min\{ 1, x + \frac{1}{2} \} = x + \frac{1}{2}$,
    which implies $y + s \ge y > \min\{ 1, x + \frac{1}{2} \} = x + \frac{1}{2}$; contradicts previous claim.
\end{itemize}
Hence we have the required implementation of the gate $y = \phi(x) = \min\{ 1, \frac{1}{2} + x \}$ using a polymatrix game, where $x \in [0, 1]$ is the input.
These values of $y, s, t$ satisfy all three best-response conditions, so they give the unique NE for every fixed input, including $x = 1/2$.

We now discuss how to incorporate this gate $\phi$ into the proof of \cref{thm:bipolymat-pars}. Notice that in the proof of \cref{thm:bipolymat-pars}, we implemented the gate $p_w = \trunc[a p_u + b p_v + c]$, where $p_u, p_v \in [0, 1]$ were the inputs and $p_w$ was the output.
The polymatrix subgame that implemented this gate had a unique equilibrium except when $(a p_u + b p_v + c) \in \{ 0, 1 \}$.
Let's use the notation $\eta_{a, b, c}(p_u, p_v) = \trunc[a p_u + b p_v + c]$ to denote this gate.
We use the $\phi$ gate analysed above to avoid the $\{ 0, 1 \}$ inputs to this $\eta$ gate.

Let $M$ be a constant upper bound on $\max\{2, |a| + |b| + |c|\}$ for all gates.
Let $y_1$ be
\[
    y_1 =  \frac{a p_u + b p_v + c - 1}{4 M}  + \frac{1}{2}.
\]
As $ (a p_u + b p_v + c) \in [-M, M]$, so $ \frac{1}{4} - \frac{1}{4M} \le y_1 \le \frac{3}{4} - \frac{1}{4M}$, which implies that $y_1 \in (0, 1)$. Therefore, we can compute $y_1$ using the $\eta$ gate as
$y_1 = \eta_{\frac{a}{4 M}, \frac{b}{4 M}, \frac{1}{2} + \frac{c - 1}{4 M}}(p_u, p_v)$
without hitting the truncation points $\{0,1\}$, which also avoids the non-uniqueness issue of $\eta$. Further notice that if $a p_u + b p_v + c = 1$, then $y_1 = \frac{1}{2}$. Now, we use the $\phi$ gate to get
\begin{align*}
    y_2
    &= \phi(y_1)
    = \min\{ 1, \frac{1}{2} + y_1 \}
    = \min\{ 1, 1 + \frac{a p_u + b p_v + c - 1}{4 M} \} \\
    &= 1 + \min\{ 0, \frac{a p_u + b p_v + c - 1}{4 M} \}
    = 1 + \frac{1}{4 M} \min\{ 0, a p_u + b p_v + c - 1 \} \\
    &= 1  - \frac{1}{4M} + \frac{1}{4 M} \min\{ 1, a p_u + b p_v + c \}.
\end{align*}
So, we essentially computed the required truncation at $1$.
Let's now do the truncation at $0$. Notice that $\min\{ 1, a p_u + b p_v + c \} \in [-M, 1]$, so $\frac{3}{4} - \frac{1}{4M} \le y_2 \le 1$. Let $y_3$ be
\[
    y_3 = \frac{3}{2} - \frac{1}{4M} - y_2.
\]
As $\frac{3}{4} - \frac{1}{4M} \le y_2 \le 1$, so $\frac{1}{2} - \frac{1}{4M} \le y_3 \le \frac{3}{4}$, which in particular implies that $y_3 \in (0, 1)$. Therefore, we can compute $y_3$ using the $\eta$ gate as
$y_3 = \eta_{-1,0,\frac{3}{2} - \frac{1}{4M}}(y_2, y_2)$
without hitting the truncation points $\{0,1\}$. Now we use the $\phi$ gate to get
\begin{align*}
    y_4
    &= \phi(y_3)
    = \min\{ 1, \frac{1}{2} + y_3 \}
    = \min\{ 1, \frac{1}{2} + \frac{3}{2} - \frac{1}{4M} - y_2 \} \\
    &= \min\{ 1, 2 - \frac{1}{4M} - (1  - \frac{1}{4M} + \frac{1}{4 M} \min\{ 1, a p_u + b p_v + c \}) \} \\
    &= \min\{ 1, 1 - \frac{1}{4 M} \min\{ 1, a p_u + b p_v + c \} \} \\
    &= 1 + \frac{1}{4 M} \min\{ 0, - \min\{ 1, a p_u + b p_v + c \} \} \\
    &= 1 - \frac{1}{4 M} \max\{ 0, \min\{ 1, a p_u + b p_v + c \} \} \\
    &= 1 - \frac{1}{4 M} \trunc[a p_u + b p_v + c].
\end{align*}
Hence, we have successfully implemented $\trunc[a p_u + b p_v + c]$ maintaining uniqueness using the sequence of gates $\eta$, $\phi$, $\eta$, and $\phi$.
To feed $y_4$ into another circuit gate, we substitute $4M(1-y_4)$ for its input and adjust the coefficients of its first $\eta$ gate accordingly; the last two gates keep all decoded outputs in $[0,1]$, including in cyclic circuits.
The approximation guarantee follows by bounding the errors through the four gates, scaling payoffs by a suitable constant, and rounding decoded values close to $0$ or $1$.

Finally, the constructed polymatrix game is $3$-colourable:
All the input and output players of the $\eta$ and $\phi$ gates never interact directly; they interact only through the auxiliary players; hence, they can be assigned a single colour.
The auxiliary players never interact with players outside their own gate, and there are at most two auxiliary players in each gate; hence, the remaining two colours are sufficient to colour all the auxiliary players.
Each circuit gate is replaced by a subgame of constant size, so the circuit's constant degree gives constant degree in the game.
The bound on the circuit coefficients makes $M$ and all scaled payoff entries constants.
This proves all the conclusions of \cref{thm:bipolymat-pars} without requiring exact circuit solutions to avoid truncation points.
\end{proof}

\subsubsection{Incompatibility of Uniqueness and Truncation for \bipolymat}  \label{sec:unique-vs-truncation}
In this section, we argue why a parsimonious reduction from \gcircuit to \bipolymat is unlikely using standard techniques without ensuring that the exact solutions of the \gcircuit instances avoid truncation points (\cref{thm:gcircuit-pars} \eqref{thm:gcircuit-pars:avoid-truncation}).
Given that such reductions are possible from \gcircuit to $3$-colourable \polymat, this argument also indicates that parsimonious reductions from $3$-colourable \polymat to \bipolymat, and therefore to \bimat, face the same obstruction within this gadget model.

The reductions from \gcircuit (and from arithmetic circuits in general) to \polymat try to implement individual gates using polymatrix games.
In the game encoding a gate, there are designated input and output players whose mixed strategies encode the gate's input and output variables.
The players encoding the input variables have zero payoffs in the game (their payoffs may depend on players in games corresponding to other gates, where they are the output variables).
There may also be several auxiliary players who help implement the gate's logic.
In our case, we need to implement the non-linear truncation operation using a bipartite polymatrix game while ensuring that there is always a unique NE for every valid input to the gate. We show that this is impossible under the assumptions in the formalisation below.

\begin{lemma}\label{lm:unique-affine}
Let $(U, V, U_I, V_I)$ be four disjoint sets of players in a polymatrix game.
Think of $U_I \cup V_I$ as the input players, and $U \cup V$ as the auxiliary and output players.
For each player $r$, let $A_r$ be its finite set of pure actions, and let $\Delta(A_r)$ denote the simplex of mixed strategies.
Let
\[
    X \subseteq \prod_{u \in U_I} \Delta(A_u), \qquad Y \subseteq \prod_{v \in V_I} \Delta(A_v),
\]
be nonempty compact convex sets. For every pair $(x, y) \in X \times Y$, we obtain an induced game $G_{x,y}$ on the players $U \cup V$ by fixing the mixed strategies of the players in $U_I$ and $V_I$ to $x$ and $y$, respectively.
Assume the following:
\begin{enumerate}
    \item The payoffs of the players in $U_I \cup V_I$ do not depend upon the actions of any player in the game. The strategies of these players encode the input.
    \item For every player $u \in U$, the payoff of $u$ depends only on the actions of players in $V \cup V_I$.
    \item For every player $v \in V$, the payoff of $v$ depends only on the actions of players in $U \cup U_I$.
    \item For every $(x, y) \in X \times Y$, the induced game $G_{x,y}$ has a unique NE.
\end{enumerate}
Notice that the polymatrix game is bipartite with sides $U \cup U_I$ and $V \cup V_I$. Given the assumptions, we claim that there exist affine maps
\[
    \phi : X \to \prod_{u \in U} \Delta(A_u),
    \qquad
    \psi : Y \to \prod_{v \in V} \Delta(A_v),
\]
such that for every $(x, y) \in X \times Y$, the unique NE of $G_{x,y}$ is exactly $(\phi(x), \psi(y))$. In particular, the equilibrium strategies of the players in $U$ depend only on the strategies of the input players in $U_I$, and this dependence is affine; symmetrically, the equilibrium strategies of the players in $V$ depend only on the strategies of the input players in $V_I$, and this dependence is also affine. In particular, no non-affine gate, e.g., a truncation gate, can be implemented by such a bipartite polymatrix game on a convex domain $X \times Y$ while uniqueness holds throughout the domain.
\end{lemma}

\begin{proof}
We will prove the lemma in two stages.
First, we fix $y \in Y$ and vary only $x \in X$. We shall show that, under uniqueness, the equilibrium profile of the players in $V$ is actually independent of $x$, while the equilibrium profile of the players in $U$ is affine in $x$.
Next, we apply the symmetric statement with the roles of the two sides interchanged, and then combine the two conclusions.

Let us fix an arbitrary $y \in Y$. For each $x \in X$, let $(p(x),q(x))$ denote the unique NE of the game $G_{x,y}$, where $p(x) \in \prod_{u\in U} \Delta(A_u)$ and $q(x) \in \prod_{v\in V} \Delta(A_v)$ are the joint mixed strategies of the players in $U$ and $V$, respectively. We will prove that $q(x)$ is constant on $X$ and $p(x)$ is affine on $X$.

Let us now examine the players' payoffs for pure strategies.
Consider a player $u \in U$ and a pure action $a \in A_u$.
Since the payoff of $u$ depends only on the actions of players in $V \cup V_I$,
and since the mixed strategies of the players in $V_I$ have been fixed to $y$,
the expected payoff to $u$ from playing pure action $a$ against a mixed-strategy profile $q$ of the players in $V$ is a function only of $q$.
Denote this function by $\alpha_{u,a}^{y}(q)$.
Because the game is polymatrix and finite, $\alpha_{u,a}^{y}(q)$ is an affine function of $q$. Indeed, the payoff of $u$ is the sum of its pairwise payoffs against the players in $V \cup V_I$; the contribution from $V_I$ is constant because $y$ is fixed, and the contribution from $V$ is linear in $q$.
Let us now consider a player $v \in V$ and a pure action $b \in A_v$.
Since the payoff of $v$ depends only on the actions of players in $U \cup U_I$,
the expected payoff to $v$ from playing pure action $b$ against a mixed-strategy profile $p$ of the players in $U$ and an input profile $x \in X$ is a function of $(p,x)$.
Denote this function by $\beta_{v,b}(p,x)$.
Again, because the game is polymatrix and finite, $\beta_{v,b}(p,x)$ is affine in the pair $(p,x)$.

A mixed-strategy profile $(p,q)$ is an NE of $G_{x,y}$ if and only if the following best-response inequalities hold.
For every player $u \in U$, the mixed strategy $p_u$ must be a best response to $q$. Equivalently, for every pure action $a \in A_u$,
\begin{equation} \label{eq:unique-affine:ne:1}
    \sum_{a' \in A_u} p_u(a') \, \alpha_{u,a'}^{y}(q) \ge \alpha_{u,a}^{y}(q).
\end{equation}
Similarly, for every player $v \in V$, the mixed strategy $q_v$ must be a best response to $(p, x)$. Equivalently, for every pure action $b \in A_v$,
\begin{equation} \label{eq:unique-affine:ne:2}
    \sum_{b' \in A_v} q_v(b') \, \beta_{v,b'}(p,x) \ge \beta_{v,b}(p,x).
\end{equation}
These are finitely many weak inequalities involving affine functions.
Let us now prove our first important claim that $q(x)$ can take only finitely many values.

\begin{lemma}\label{lm:unique-affine:finite}
The set $\{q(x) \mid x \in X \}$ is finite.
\end{lemma}
\begin{proof}
For any mixed strategy $z_r \in \Delta(A_r)$ of player $r$, we denote the support of $z_r$ as
\[
    \supp(z_r) = \{ a \in A_r \mid z_r(a) > 0 \}.
\]
A support profile for the game on $U \cup V$ is a tuple
\[
    S = \bigl( (S_u)_{u \in U}, (T_v)_{v \in V} \bigr),
\]
where $S_u \subseteq A_u$ for each $u \in U$, and $T_v \subseteq A_v$ for each $v\in V$.
Since every player has finitely many actions, there are only finitely many support profiles.

Now fix a support profile $S = \bigl( (S_u)_{u\in U}, (T_v)_{v\in V} \bigr)$.
Define $Q_S$ to be the set of all joint mixed strategies $q \in \prod_{v \in V} \Delta(A_v)$ such that
\begin{enumerate}
    \item for every player $u \in U$, \emph{every} action in $S_u$ is a best response to $q$, i.e.,
    \begin{equation}
        \alpha_{u,a}^{y}(q) = \max_{a' \in A_u} \alpha_{u,a'}^{y}(q) \qquad \text{for all } a\in S_u;  \label{eq:unique-affine:supp:1}
    \end{equation}

    \item for every player $v \in V$, the support of $q_v$ is \emph{contained} in $T_v$, i.e.,
    \begin{equation}
        \supp(q_v) \subseteq T_v.  \label{eq:unique-affine:supp:2}
    \end{equation}
\end{enumerate}
Notice that $Q_S$ could be empty if $(S_u)_{u\in U}$ and $(T_v)_{v\in V}$ are not consistent with each other, e.g., if the constraint \eqref{eq:unique-affine:supp:2} associated with $(T_v)_{v\in V}$ restricts $q$ in a way that the best response constraints in \eqref{eq:unique-affine:supp:1} associated with $(S_u)_{u\in U}$ can no longer be satisfied.
The crucial property of $Q_S$ to note is the following:
For any $q \in Q_S$, notice that \eqref{eq:unique-affine:supp:2} represents a set of feasibility constraints (on which actions are allowed to be in the support), but the exact value of $q$ is constrained by \eqref{eq:unique-affine:supp:1},
which depend only on the functions $\alpha_{u,a}^{y}$,
which depend only upon the fixed $y$ but do not depend upon $x$.
Hence, the set $Q_S$ does not depend upon $x$.

We claim that if, for some $x \in X$, the equilibrium $(p(x),q(x))$ has support profile $S$, then $Q_S = \{ q(x) \}$. Let us first show that $q(x) \in Q_S$. Indeed, since $(p(x),q(x))$ has the support profile $S$,
\begin{itemize}
    \item every action in $S_u = \supp(p_u(x))$ is played with positive probability in a best response to $q(x)$, thus every action in $S_u$ is itself a best response to $q(x)$;
    \item for every $v \in V$, $\supp(q_v(x)) = T_v$, and thus $\supp(q_v(x)) \subseteq T_v$.
\end{itemize}
Therefore, $q(x) \in Q_S$. Now consider an arbitrary $q' \in Q_S$. We show that $(p(x),q')$ is also an NE of $G_{x,y}$.
\begin{itemize}
    \item Consider a player $u \in U$.
    The support of $p_u(x)$ is $S_u$.
    Since $q' \in Q_S$, every action in $S_u$ is a best response to $q'$.
    Therefore, $p_u(x)$, being a mixed strategy supported only on best-response pure actions, is itself a best response to $q'$.

    \item Consider a player $v \in V$.
    Since $(p(x),q(x))$ is an NE of $G_{x,y}$, every action in the support $T_v = \supp(q_v(x))$ is a best response to $(p(x),x)$.
    Since $q'_v$ is supported on $T_v$, it follows that $q'_v$ is also a best response to $(p(x),x)$.
\end{itemize}
Thus, every player in $U$ and $V$ is best responding in $(p(x),q')$, hence $(p(x),q')$ is an NE of $G_{x,y}$. By the uniqueness assumption, $G_{x,y}$ has only one NE, namely $(p(x),q(x))$, therefore $q' = q(x)$ and $Q_S = \{ q(x) \}$.

We have shown that for each support profile $S$ that occurs at an equilibrium for some $x\in X$, the set $Q_S$ is a singleton. Since there are only finitely many support profiles, the set of all values $q(x)$ is finite.
\end{proof}

We now build upon \cref{lm:unique-affine:finite} to show that $q(x)$ is in fact a constant for all $x \in X$.

\begin{lemma} \label{lm:unique-affine:const}
$q(x) = q^* \quad \text{for all } x \in X$, for some $q^* \in \prod_{v \in V} \Delta(A_v)$.
\end{lemma}
\begin{proof}
Assume for contradiction that $q(x)$ is not constant in $X$.
Then there exist $x^0, x^1 \in X$ such that $q(x^0) \neq q(x^1)$.
Because $X$ is convex, the entire line segment
\[
    x(t) = (1-t)x^0 + tx^1, \qquad t \in [0,1],
\]
lies in $X$. Define $g(t) = q(x(t))$. By \cref{lm:unique-affine:finite}, the image of $g$ is finite. However, since we assumed $g(0) = q(x^0) \neq q(x^1) = g(1)$, the function $g$ is not constant.

Choose a value $\overline{q}$ in the image of $g$.
Let $A = \{ t \in [0,1]: g(t) = \overline{q} \}$.
As $\overline{q}$ was assumed to be in the image of $g$, so $A$ is non-empty.
Further, as $g$ is not constant, $A$ is a proper subset of the interval $[0, 1]$ and has a boundary point $t^*$ relative to $[0,1]$.
By the definition of a boundary point, there exist sequences $t_n \in A$ and $s_n \in [0,1] \setminus A$ such that $t_n\to t^*$ and $s_n\to t^*$.
By construction,
\begin{equation} \label{eq:unique-affine:const:q1}
    g(t_n) = q(x(t_n)) = \overline{q}, \qquad\text{for all }n.
\end{equation}
Since the image of $g$ is finite, there is an infinite subsequence of $(s_n)$, such that $g$ takes a fixed value in that subsequence. Slightly overloading notation, we represent this subsequence by $(s_n)$. So, we have
\begin{equation} \label{eq:unique-affine:const:q2}
    g(s_n) = q(x(s_n))= \tilde{q}, \qquad \text{for all }n,
\end{equation}
for some fixed $\tilde{q} \neq \overline{q}$.
Now the strategy space of the players in $U$ is the compact set $\prod_{u\in U} \Delta(A_u)$.
Hence, after passing to subsequences if necessary, we may assume
\begin{equation} \label{eq:unique-affine:const:p12}
    p(x(t_n)) \to \overline{p},
    \qquad p(x(s_n)) \to \tilde{p},
\end{equation}
for some strategy profiles $\overline{p}$ and $\tilde{p}$ of the players in $U$.
We will show that both $(\overline{p},\overline{q})$ and $(\tilde{p},\tilde{q})$ are NEs of the game $G_{x(t^*),y}$.
Since $\overline{q}\neq \tilde{q}$, this will contradict uniqueness.

Let us look at the first limit equilibrium $(\overline{p},\overline{q})$.
Fix $u \in U$ and a pure action $a\in A_u$.
For every $n$, since $(p(x(t_n)),\overline{q})$ is an NE of the game $G_{x(t_n),y}$, inequality \eqref{eq:unique-affine:ne:1} gives
\[
    \sum_{a'\in A_u} p_u(x(t_n))(a') \, \alpha_{u,a'}^{y}(\overline{q})
    \ge \alpha_{u,a}^{y}(\overline{q}).
\]
Now let $n \to \infty$. By \eqref{eq:unique-affine:const:p12}, $p_u(x(t_n)) \to \overline{p}_u$, so we obtain
\begin{equation} \label{eq:unique-affine:const:ne1}
    \sum_{a'\in A_u} \overline{p}_u(a') \, \alpha_{u,a'}^{y}(\overline{q})
    \ge \alpha_{u,a}^{y}(\overline{q}).
\end{equation}
Since this holds for every $a\in A_u$, the mixed strategy $\overline{p}_u$ is a best response to $\overline{q}$.
Now fix $v \in V$ and a pure action $b \in A_v$.
For every $n$, since $(p(x(t_n)), \overline{q})$ is a Nash equilibrium of $G_{x(t_n),y}$, inequality \eqref{eq:unique-affine:ne:2} gives
\[
    \sum_{b' \in A_v} \overline{q}_v(b') \, \beta_{v,b'}(p(x(t_n)),x(t_n))
    \ge \beta_{v,b}(p(x(t_n)),x(t_n)).
\]
As $n \to \infty$, we have $p(x(t_n)) \to \overline{p}$ and $x(t_n) \to x(t^*)$, and each $\beta_{v,b}$ is continuous. Therefore,
\begin{equation} \label{eq:unique-affine:const:ne2}
    \sum_{b' \in A_v} \overline{q}_v(b') \, \beta_{v,b'}(\overline{p},x(t^*))
    \ge \beta_{v,b}(\overline{p},x(t^*)).
\end{equation}
Since this holds for every $b\in A_v$, the mixed strategy $\overline{q}_v$ is a best response to $(\overline{p}, x(t^*))$.
Since \eqref{eq:unique-affine:const:ne1} and \eqref{eq:unique-affine:const:ne2} hold for every $u \in U$ and every $v \in V$, the profile $(\overline{p},\overline{q})$ is an NE of $G_{x(t^*),y}$.

Let us now look at the second limit equilibrium $(\tilde{p},\tilde{q})$.
The same argument, applied to the sequence $(s_n)$, shows that $(\tilde{p},\tilde{q})$ is also an NE of $G_{x(t^*),y}$.

Since $\overline{q}\neq \tilde{q}$, the NEs $(\overline{p},\overline{q})$ and $(\tilde{p},\tilde{q})$ are distinct. This contradicts the uniqueness of NE for the game $G_{x(t^*),y}$.
Therefore, our contradiction assumption was false, and $q(x)$ must be constant on $X$.
\end{proof}

Given \cref{lm:unique-affine:const}, let us denote the constant value of $q(x)$ as $q^*$, i.e., $q(x) = q^*$ for all $x \in X$. We now show that $p(x)$ is affine on $X$.

\begin{lemma} \label{lm:unique-affine:affine}
$p(x)$ is affine on $X$.
\end{lemma}
\begin{proof}
Now that $q(x) = q^*$ is fixed for all $x \in X$, define
\[
    \Omega = \Big\{(p,x) \in \Big(\prod_{u \in U} \Delta(A_u) \Big) \times X \mid
        \text{$p$ is a best response to } q^*,
        \text{ and } q^*\text{ is a best response to }(p,x) \Big\}.
\]
We first prove the following two properties:
(i) $\Omega$ is convex;
(ii) for every $x \in X$, the set $\Omega_x = \{p \mid (p,x) \in \Omega \}$ consists of exactly one point, namely $p(x)$.
Once these are established, we will show that the affine property follows immediately.

Let's prove the convexity of $\Omega$.
We consider the two defining conditions of $\Omega$ separately:
\begin{itemize}
    \item $p$ is a best response to $q^*$:
    Fix $u \in U$, and define the set of pure best responses of player $u$ against $q^*$ by
    \[
        R_u = \Bigl\{ a \in A_u \ \big| \ \alpha_{u,a}^{y}(q^*) = \max_{a' \in A_u} \alpha_{u,a'}^{y}(q^*) \Bigr\}.
    \]
    A mixed strategy $p_u$ is a best response to $q^*$ if and only if $\supp(p_u) \subseteq R_u$. The set of such $p_u$ is a face of the simplex $\Delta(A_u)$, hence convex.
    Therefore, the set of all joint strategies $p$ such that every $p_u$ is a best response to $q^*$ is a product of convex sets, hence convex.

    \item $q^*$ is a best response to $(p,x)$:
    Fix $v \in V$. The mixed strategy $q_v^*$ is a best response to $(p,x)$ if and only if every pure action in its support has payoff at least as high as every pure action of player $v$ against this fixed $(p,x)$. Equivalently, for every $b \in \supp(q_v^*)$ and every $b' \in A_v$, we have
    \begin{equation} \label{eq:unique-affine:affine:1}
        \beta_{v,b}(p,x) \ge \beta_{v,b'}(p,x).
    \end{equation}
    Since each $\beta_{v,b}(p,x)$ is affine in $(p,x)$, each inequality in \eqref{eq:unique-affine:affine:1} defines a convex set.
    Intersecting finitely many such convex sets, we obtain a convex set of pairs $(p,x)$ for which $q_v^*$ is a best response.
    Doing this for every $v \in V$, we conclude that the set of pairs $(p,x)$ for which $q^*$ is a best response to $(p,x)$ is convex.
\end{itemize}
Since $\Omega$ is the intersection of the convex sets from the above two conditions, it follows that $\Omega$ is convex.

Let us now prove that $\Omega_x$ is a singleton set for every $x \in X$.
Fix $x\in X$.
First, $(p(x),x) \in \Omega$.
Indeed, $(p(x),q(x))$ is the unique NE of $G_{x,y}$ and $q(x) = q^*$,
therefore $p(x)$ is a best response to $q^*$, and $q^*$ is a best response to $(p(x),x)$.
Conversely, suppose $(p',x) \in \Omega$. Then $p'$ is a best response to $q^*$, and $q^*$ is a best response to $(p',x)$. Hence, $(p',q^*)$ is a Nash equilibrium of $G_{x,y}$. By uniqueness, it must equal the unique equilibrium $(p(x),q(x)) = (p(x),q^*)$. Therefore, $p'=p(x)$. So, $\Omega_x = \{p(x)\}$.

Let us now prove the affine property.
Take any $x^1, x^2 \in X$ and any $\lambda \in [0,1]$.
Let $x = \lambda x^1 + (1-\lambda) x^2$.
Since $(p(x^1),x^1) \in \Omega$ and $(p(x^2), x^2) \in \Omega$, and $\Omega$ is convex, we also have
\[
    \bigl( \lambda p(x^1) + (1-\lambda) p(x^2), \lambda x^1 + (1-\lambda)x^2 \bigr)
    = \bigl( \lambda p(x^1) + (1-\lambda) p(x^2), x \bigr) \in \Omega.
\]
Now the set $\Omega_x$ is singleton and is equal to $\Omega_x = \{ p(\lambda x^1 + (1-\lambda) x^2) \}$.
Therefore, it must be that
\[
    p\bigl(\lambda x^1 + (1-\lambda) x^2 \bigr) = \lambda p(x^1) + (1-\lambda) p(x^2).
\]
Hence $p$ is affine on $X$.
\end{proof}

This completes the first half of the proof:
for each fixed $y \in Y$, the map $x \mapsto q(x)$ is constant, and the map $x \mapsto p(x)$ is affine, where $(p(x), q(x))$ is the unique NE of the game $G_{x,y}$.

By symmetry, we also get the following:
for each fixed $x \in X$, the map $y \mapsto \widehat{p}(y)$ is constant, and the map $y \mapsto \widehat{q}(y)$ is affine, where $(\widehat{p}(y), \widehat{q}(y))$ is the unique NE of the game $G_{x,y}$.

Let us combine these two results.
For every $(x,y) \in X \times Y$, let $(p(x,y), q(x,y))$ denote the unique NE of $G_{x,y}$.
We already proved that the map $x \mapsto q(x,y)$ is a constant for each fixed $y$.
Therefore, for every $y \in Y$, there exists a $\psi(y)$ such that $q(x,y) = \psi(y)$ for all $x \in X$.
In other words, $q(x,y)$ depends only on $y$.
Similarly, we get that $p(x,y)$ depends only on $x$, and for every $x \in X$, there exists a $\phi(x)$ such that $p(x,y) = \phi(x)$ for all $y \in Y$.
Thus the unique equilibrium of $G_{x,y}$ is $(\phi(x), \psi(y))$.

It remains to check that $\phi$ is affine on $X$ and $\psi$ is affine on $Y$.
Fix any $y_0 \in Y$. We know that the map $x \mapsto p(x,y_0)$ is affine on $X$. But this map is exactly $\phi$. Hence, $\phi$ is affine on $X$. A similar argument shows that $\psi$ is affine on $Y$.
\end{proof}

\section{\bipolymat to \bimat} \label{sec:poly2bi}

We give a parsimonious reduction between \bipolymat and \bimat.
Given any bipartite polymatrix game, we construct a bimatrix game such that there is a bijection between the NEs of the input polymatrix game and the constructed bimatrix game. As a corollary, if the polymatrix game has a unique NE then the bimatrix game also has a unique NE. Notice that the opposite direction is trivial because a bimatrix game is a bipartite polymatrix game.

We assume that all entries in the payoff matrices in the input polymatrix games have values in $[0,1]$, and we ensure that our constructed bimatrix games also have payoffs in $[0,1]$.

\begin{theorem} \label{thm:bimat-pars}
$\delta$-WSNE-\bipolymat can be reduced to $\eps$-WSNE-\bimat, where $\eps$ is equal to $\delta$ divided by a polynomial in the number of players.
In particular, for $0\leq\delta<1$, if a $\delta$-WSNE-\bipolymat instance has
at most $n$ players on each side,
at most $m$ actions per player,
and all payoff matrices with values in $[0,1]$,
then it can be reduced to an $\eps$-WSNE-\bimat instance
with $\eps = \delta/128n^2$,
with both players having at most $(m+1)n$ actions,
and with the payoff matrices having values in $[0,1]$.
The reduction also ensures that there is a bijection between the NEs of the \bipolymat instance and the \bimat instance.
\end{theorem}

\begin{proof}
Let $G$ denote the input bipartite polymatrix game.
Assume that $G$ has at most $n$ players on each side with at most $m$ actions per player
and all the payoff matrices having values in $[0,1]$.
For convenience, let us extend $G$ as follows:
\begin{itemize}
    \item Let us assume that $G$ has $2n$ players, with $n$ players on each side of the bipartite polymatrix game. If a side has fewer players, we add a few dummy players to this smaller side. All the old players have zero payoffs against these new dummy players, so their behaviour is unaffected. The dummy players have a payoff of $1$ for the first action (through their interaction with some old player, irrespective of the action of the old player) and a payoff of $0$ for other actions.
    So, the first action is dominant for these dummy players, and they always play this action in an exact NE or a $\delta$-WSNE with $\delta<1$.

    \item Let us also assume that each player has exactly $m$ actions. If a player has fewer than $m$ actions, we add a few dummy actions for this player that always give a total payoff of $-1$ (assign $-1$ against one fixed opposite-side player and $0$ against the others). Note that the old actions give a payoff of at least $0$, so the dummy actions are dominated and never played in an exact NE or a $\delta$-WSNE with $\delta<1$.
\end{itemize}
Note that these modifications to the game $G$ did not change its equilibrium properties --- the old players essentially play the same game as before and the new players play their unique strictly dominant strategies.

When extending a payoff matrix by a dummy action of the opponent, copy any fixed old column for the other player.
These payoffs do not affect equilibria because the dummy action is never played.
After these additions, all entries in the payoff matrices lie in $[-1,1]$, which is the bound used below.
We assume that $G$ satisfies the above properties for the rest of the proof.
We use the following notation for $G$:
We index the $n$ players on each side of the bipartite polymatrix game using $[n]$, and we index their actions by $[m]$.
For player $i \in [n]$ on the left side and player $j \in [n]$ on the right side, and action $s \in [m]$ of player $i$ and action $t \in [m]$ of player $j$,
let the payoff of player $i$ be denoted by $A^{ij}_{st}$ and of player $j$ be denoted by $B^{ij}_{st}$.

\paragraph{Construction.}
We construct a suitable bimatrix game $(A, B)$ based on $G$.
In our constructed bimatrix game $(A, B)$, both players have $(m + 1) n$ actions, and the row (column) player simulates the actions of all the players on the left (right) side of the bipartite polymatrix game. For now, we set the payoffs in the constructed bimatrix game $(A, B)$ to be in the range $[-6n, 6n]$. At the end of the proof, we normalise the payoffs and suitably adjust the approximation ratios.

The actions of the players are as follows:
Each player has the action set $\{ (i, t) \mid i \in [n],\ t \in [m] \} \ \bigcup \ \{ i + n \mid i \in [n] \} $, where the first $mn$ actions of type $(i, t)$ are called the \emph{primary} actions and the last $n$ actions are called the \emph{secondary} actions.
We call $i$ in $(i, t)$ a \emph{primary index}, which will correspond to the $i$-th player on one of the sides of $G$ (on the left or the right side of the bipartite polymatrix game $G$ depending upon whether we are looking at the row or the column player of $(A, B)$, respectively).
We use $t$ in $(i, t)$ to denote player $i$'s action in $G$.
Finally, we call an action $i$ among the last $n$ actions a \emph{secondary index}. Throughout the proof, when we say that a player plays an index $i \in [2n]$, we mean that the player plays an action with the index $i$: a primary action $(i,t)$ for some $t \in [m]$ if $i \in [n]$ or the secondary action $i$ if $i \in [2n] \setminus [n]$, as applicable.

We embed the polymatrix game $G$ in the top-left block of $(A, B)$ corresponding to the $mn$ primary actions.
We set the payoffs of the secondary actions to ensure that the two players mix uniformly over their primary indices in an NE (approximately uniformly in an approximate NE).
This uniformity over the primary indices ensures that when choosing among the primary actions within each index, the players face the same payoff structure as the polymatrix game (scaled by a positive constant).

Let $M = 6n$.
We next construct the payoff matrices $A$ and $B$ of the bimatrix game, where $A_{\alpha, \beta}$ and $B_{\alpha, \beta}$ denote the payoffs of the row and column players, when the row and column players play actions $\alpha$ and $\beta$, respectively.
\begin{itemize}
    \item \emph{Both row and column players play primary actions.} The payoffs correspond to the top-left blocks of the payoff matrices $A$ and $B$.
    \[
        A_{(i,s),(j,t)} = A^{ij}_{st}, \qquad B_{(i,s),(j,t)} = B^{ij}_{st}, \qquad\text{for $i, j \in [n]$ and $s, t \in [m]$.}
    \]

    \item \emph{Either the row or the column player plays a secondary action.}
    There are two possible cases, depending on who plays the secondary action.
    The payoffs correspond to the top-right and bottom-left blocks of the payoff matrices $A$ and $B$.
    In these cases, the payoffs are zero-sum and depend only on the indices the players choose (but not on the choice of primary action within an index).
    \begin{align*}
        A_{i+n,(j,t)} &= A_{(i,s), j+n} = \begin{cases}
            M, &\text{if $i = j$},\\
            0, &\text{otherwise},
        \end{cases}\\
        B_{i+n,(j,t)} &= -A_{i+n,(j,t)} = B_{(i,s), j+n} = -A_{(i,s), j+n}, \qquad \text{for $i, j \in [n]$ and $s, t \in [m]$.}
    \end{align*}

    \item \emph{Both players play secondary actions.} Then the payoffs are all zero.
    \[
        A_{i+n, j+n} = B_{i+n, j+n} = 0, \qquad \text{for $i, j \in [n]$}.
    \]
\end{itemize}
In other words, when both players play primary actions, then the payoffs encode the polymatrix game $G$'s payoffs.
But when either player plays a secondary action, then the row player gets a positive payoff of $M$ and the column player gets a negative payoff of $-M$ if and only if $|i - j| = n$. Else the payoffs are zero. \cref{tab:bimatrix} shows the payoff matrices of the constructed bimatrix game $(A, B)$ for $n = 3$ and $m = 2$.

\begin{table}[t]
    \centering
    \renewcommand{\red}[1]{\textcolor{red}{#1}}
    \renewcommand{\blue}[1]{\textcolor{blue}{#1}}
    \newcommand{\rAbB}[2][2]{%
        \begin{tabular}{@{}cc@{}}
        & \small \blue{$B^{#1}_{#2}$} \\
        \small \red{$A^{#1}_{#2}$} &
        \end{tabular}
    }

    \newcommand{\MM}{%
        \begin{tabular}{@{}cc@{}}
        & \small \blue{$-M$} \\
        \small \red{$M$} &
        \end{tabular}
    }
    \setlength{\tabcolsep}{2pt}
    \begin{tabular}{| c : c | c : c | c : c | c | c | c | }
        \hline
        \rAbB[11]{11} & \rAbB[11]{12} &
        \rAbB[12]{11} & \rAbB[12]{12} &
        \rAbB[13]{11} & \rAbB[13]{12} &
        \MM & &
        \\
        \hdashline
        \rAbB[11]{21} & \rAbB[11]{22} &
        \rAbB[12]{21} & \rAbB[12]{22} &
        \rAbB[13]{21} & \rAbB[13]{22} &
        \MM & &
        \\

        \hline
        \rAbB[21]{11} & \rAbB[21]{12} &
        \rAbB[22]{11} & \rAbB[22]{12} &
        \rAbB[23]{11} & \rAbB[23]{12} &
        & \MM &
        \\
        \hdashline
        \rAbB[21]{21} & \rAbB[21]{22} &
        \rAbB[22]{21} & \rAbB[22]{22} &
        \rAbB[23]{21} & \rAbB[23]{22} &
        & \MM &
        \\

        \hline
        \rAbB[31]{11} & \rAbB[31]{12} &
        \rAbB[32]{11} & \rAbB[32]{12} &
        \rAbB[33]{11} & \rAbB[33]{12} &
        & & \MM
        \\
        \hdashline
        \rAbB[31]{21} & \rAbB[31]{22} &
        \rAbB[32]{21} & \rAbB[32]{22} &
        \rAbB[33]{21} & \rAbB[33]{22} &
        & & \MM
        \\

        \hline
        \MM & \MM & & & & & & &
        \\
        \hline
        & & \MM & \MM & & & & &
        \\
        \hline
        & & & & \MM & \MM & & &
        \\
        \hline
    \end{tabular}
    \caption{Constructed bimatrix game for $n = 3$ and $m = 2$. The \red{bottom-left red} (\blue{top-right blue}) value in each cell represents the row (column) player's payoff. The blanks are zero payoffs.}
    \label{tab:bimatrix}
\end{table}

\paragraph{Analysis.}
We present the analysis in two parts. First, we show the bijection between the NEs of the input polymatrix game $G$ and the constructed bimatrix game $(A, B)$, which in particular implies that if $G$ has a unique equilibrium, then so does $(A, B)$. Then we extend this analysis to show that approximate-WSNEs of $(A, B)$ encode approximate-WSNEs of $G$.

\medskip
\noindent \emph{Bijection of the NEs.}
Let $(x, y)$ denote an NE of the bimatrix game $(A, B)$, where $x$ and $y$ are indexed as follows:
\begin{itemize}
    \item Let $x_{is}$ be the probability that the row player plays primary action $(i, s)$. Let $x_i = \sum_{s \in [m]} x_{is}$ and $p_{is} = x_{is} / x_i$ (arbitrary if $x_i = 0$).
    Similarly, let $y_{jt}$ be the probability that the column player plays primary action $(j, t)$, $y_j = \sum_{t \in [m]} y_{jt}$, and $q_{jt} = y_{jt} / y_j$ (arbitrary if $y_j=0$).
    We shall prove that the $x_i$'s and $y_j$'s are all strictly positive and exactly equal within each player’s primary indices, across $i \in [n]$ and $j \in [n]$, and $(p, q)$ is an NE of the polymatrix game $G$.

    \item Let $x_i$ and $y_j$ be the probabilities that the row and column players, respectively, play secondary actions $i, j \in [2n] \setminus [n]$.
\end{itemize}
Let's denote the mapping from $(x, y)$ to $(p, q)$ defined above as $\phi$, where $(p, q) = \phi(x, y)$.

We next present four lemmas that together prove the bijection between the NEs of $G$ and $(A, B)$.
The first lemma shows that the two players in $(A, B)$ assign positive probability to every index.

\begin{lemma}\label{lm:positive-prob-exact}
$x_i, y_i > 0$ for all $i \in [2n]$.
\end{lemma}

\begin{proof}
Consider the bijection $f : [2n] \to [2n]$
\[
    f(i) = \begin{cases}
        i + n, &\text{if $i \in [n]$},\\
        i - n, &\text{if $i \in [2n] \setminus [n]$}.
    \end{cases}
\]
We first show that if $y_{i} = 0$ for some $i \in [2n]$, then $x_{f(i)} = 0$.
Fix a column index $i$ with $y_i = 0$ and consider the row index $f(i)$.
We have two cases:
\begin{itemize}
    \item $f(i) \in [n]$, i.e., $f(i)$ is a primary index.

    For playing $f(i)$, the row player gets a utility of at most $1$ from the top-left primary-primary block, as all the payoffs in the top-left block are in $[-1, 1]$.
    Further, the only other non-zero payoff for row index $f(i)$ corresponds to the column index $i$ in the top-right primary-secondary block. But $y_i = 0$. So, the row player gets a utility of at most $1$ for playing index $f(i)$.

    On the other hand, there must be a column index $j \neq i$ with $y_j \ge 1/(2n - 1)$. For the corresponding row index $f(j)$, the row player gets a utility of at least $-1$ from the top/bottom-left block (depending upon whether $f(j)$ is a primary or secondary index) and gets a utility of $y_j M \ge M / (2n - 1) = 6n / (2n - 1) > 3$ from the column index $j$. So, the total utility for playing $f(j)$ is at least $3 - 1 = 2$, which is strictly more than $1$. Therefore, $x_{f(i)} = 0$.

    \item $f(i) \in [2n] \setminus [n]$, i.e., $f(i)$ is a secondary index.

    The argument in this case is similar to that in the previous case. For playing index $f(i)$, the row player gets exactly $0$ utility because $y_i = 0$ and row index $f(i)$ has non-zero payoff only for column index $i$. On the other hand, as argued in the previous case, there must be some other row index for which the utility is at least $M/(2n-1) - 1 > 2 > 0$. Therefore, $x_{f(i)} = 0$.

\end{itemize}

We now prove that if $x_i = 0$ for some $i \in [2n]$, then we get a contradiction.
Fix a row index $i$ with $x_i = 0$ and consider the column index $f(i)$.
We again have two cases. If $f(i) \in [n]$ is a primary index, then the column player gets a utility of at least $-1$ from the top-left block and exactly $0$ from the bottom-left block. On the other hand, if $f(i) \in [2n] \setminus [n]$ is a secondary column index, then the only non-zero payoff is in row index $i$, but $x_i = 0$, so the column player gets a utility of exactly $0$. In either case, the column player gets a utility of at least $-1$ by playing $f(i)$.

Now, there must be a row index $j \neq i$ such that $x_j \ge 1/(2n-1)$. For playing the corresponding column index $f(j)$, the column player gets a utility of at most $1$ from the top-left block (if $f(j)$ is a primary index) and a utility of $- x_j M \le -M/(2n-1) = -6n/(2n-1) < -3$ from the row index $j$. So, the total utility of playing $f(j)$ is less than $-3 + 1 = -2$, which is strictly less than $-1$ for playing $f(i)$. Therefore, $y_{f(j)} = 0$. However, as $f(f(j)) = j$, from the argument earlier, $y_{f(j)} = 0 \implies x_j = x_{f(f(j))} = 0$, but we picked $j$ such that $x_j \ge 1/(2n-1)$; contradiction. Therefore, $x_i > 0$ for all $i \in [2n]$. As $y_i = 0 \implies x_{f(i)} = 0$ and $f$ is a bijection over $[2n]$, therefore $y_i > 0$ for all $i \in [2n]$ as well.
\end{proof}

The next lemma proves that the two players randomize uniformly over their primary indices.
\begin{lemma}\label{lm:unif-over-indices-exact}
$x_i = x_j$ and $y_i = y_j$ for all $i, j \in [n]$.
\end{lemma}

\begin{proof}
From \cref{lm:positive-prob-exact}, we know that $x_{i+n} > 0$ for all $i \in [n]$. Then the row player must be getting exactly the same utility from all these actions. Her utility for playing $i+n$ is $M y_i$, which must be equal for all $i \in [n]$, which implies $y_i = y_j$ for all $i, j \in [n]$. A similar argument, using $y_{i+n} > 0$ for all $i \in [n]$, implies $x_i = x_j$ for all $i, j \in [n]$.
\end{proof}

The next lemma shows that $(p, q) = \phi(x, y)$, where $p_{is} = x_{is}/x_i$ and $q_{is} = y_{is}/y_i$ for $i \in [n]$ and $s \in [m]$ as defined earlier, is an equilibrium of the bipartite polymatrix game $G$. In particular, $p_{is}$ ($q_{is}$) is the probability that the $i$-th player on the left (right) side of $G$ plays their $s$-th action.

\begin{lemma}\label{lm:encode-exact}
$(p,q) = \phi(x, y)$ is an NE of the polymatrix game $G$.
\end{lemma}
\begin{proof}
From \cref{lm:unif-over-indices-exact}, we know that both players play uniformly over their primary indices and with a positive probability. When choosing a primary action $(i,s)$ with $s \in [m]$ within an index $i \in [n]$, the only difference in payoff comes from the primary action choices made by the other player.
Formally, let $\beta = y_i > 0$ for any $i \in [n]$. The row player's payoff for action $(i, s)$ is
\[
    M y_{i+n} + \sum_{j \in [n], t \in [m]} A^{ij}_{st} y_{jt} = M y_{i+n} +  \sum_{j \in [n], t \in [m]} A^{ij}_{st} y_j q_{jt} = M y_{i+n} +  \beta \sum_{j \in [n], t \in [m]} A^{ij}_{st} q_{jt},
\]
which is an $(M y_{i+n})$-translated and $\beta$-scaled version of the payoff in the polymatrix game $G$ if the players on the right side were playing $q$. Similarly, the payoff of the column player will exactly correspond to a translated and scaled version of the payoff in $G$ if the players on the left side were playing $p$. Therefore, $(p, q)$ must be an NE of $G$ as $(x, y)$ is an NE of $(A, B)$.
\end{proof}

We have shown that any NE $(x, y)$ of $(A, B)$ encodes an NE $(p, q) = \phi(x, y)$ of $G$. To prove that the mapping $\phi$ of the NEs between the two games is a bijection, we need to prove two more properties. First, we need to show that there can't be two NEs $(x, y)$ and $(x', y')$ of $(A, B)$ that correspond to the same NE of $G$, i.e., $(x, y) \neq (x', y') \implies \phi(x, y) \neq \phi(x', y')$. Second, we need to show that every NE of $G$ has a corresponding NE in $(A, B)$, i.e., for every NE $(p, q)$ of $G$ there exists an NE $(x, y)$ of $(A, B)$ such that $(p, q) = \phi(x, y)$. The next lemma proves these two properties.

\begin{lemma}\label{lm:unique-exact}
For any NE $(p, q)$ of $G$, there is always exactly one NE $(x, y)$ of $(A, B)$ such that $(p, q) = \phi(x, y)$.
\end{lemma}
\begin{proof}
Fix an NE $(p, q)$ of $G$. Let $(v, w) \in \bR^{n + n}$ denote the utilities of the players in the polymatrix game $G$ in the NE $(p, q)$
\[
    v_i = \max_{s \in [m]} \sum_{j \in [n], t \in [m]} A^{ij}_{st} q_{jt}, \qquad w_j = \max_{t \in [m]} \sum_{i \in [n], s \in [m]} B^{ij}_{st} p_{is}, \qquad\text{for $i, j \in [n]$.}
\]
Note that $v_i, w_j \in [-n, n]$ as the payoffs in the matrices $A^{ij}$ and $B^{ij}$ are in $[-1, 1]$.

For now, let us assume that there exists an NE $(x, y)$ of the bimatrix game $(A, B)$ such that $(p, q) = \phi(x, y)$, and let us focus on proving the uniqueness of $(x, y)$. We defer the argument for the existence of such an $(x, y)$ to the end of the proof.

From \cref{lm:positive-prob-exact}, we know that $x_i > 0$ for all indices $i \in [2n]$. As $(x, y)$ is an NE, the row player's utility for each index must be equal, say equal to $\lambda$, which gives us the following equations
\begin{itemize}
    \item for secondary action/index $(i + n)$ where $i \in [n]$, the utility is
    \begin{align}
        \lambda = M y_i \implies y_i = \frac{\lambda}{M} \qquad\text{for all $i \in [n]$}. \label{eq:unique-exact:1}
    \end{align}

    \item for every primary index $i \in [n]$, as $x_i > 0$, there must be an $s \in [m]$ that has $x_{is} > 0$ and maximizes utility over choices of $s$. So, the utility for index $i$ is
    \begin{align}
        \lambda
            &= M y_{i+n} + \max_{s \in [m]} \sum_{j \in [n], t \in [m]} A^{ij}_{st} y_{jt}
            = M y_{i+n} + \max_{s \in [m]} \sum_{j \in [n], t \in [m]} A^{ij}_{st} y_j q_{jt} \nonumber \\
            &= M y_{i+n} + \frac{\lambda}{M} \max_{s \in [m]}  \sum_{j \in [n], t \in [m]} A^{ij}_{st} q_{jt}
            = M y_{i+n} + \frac{\lambda}{M} v_i \nonumber \\
        \implies y_{i+n} &= \frac{\lambda}{M} - \frac{\lambda}{M^2} v_i \qquad \text{for all $i \in [n]$}.  \label{eq:unique-exact:2}
    \end{align}
\end{itemize}
Notice that $v_i \le n < M = 6n$, so $y_i > 0$ for all $i \in [2n]$ as long as $\lambda > 0$.
Additionally, we have $y_{is} = y_i q_{is} = \lambda q_{is}/M$ for all $(i, s) \in [n] \times [m]$. Finally, as $y_i$ values must sum up to $1$, we have
\begin{align}
    \sum_{i \in [2n]} y_i = \lambda \left( \frac{2n}{M} - \frac{\sum_{i \in [n]} v_i}{M^2}  \right) = 1 \implies \lambda = \frac{M^2}{2nM - \sum_{i \in [n]} v_i}. \label{eq:unique-exact:3}
\end{align}
Notice that $\lambda > 0$ because $\sum_{i \in [n]} v_i \le n^2 < 2n M = 12 n^2$.
Therefore, $y$ is uniquely determined given $(p, q)$.
In a similar manner, we can show that $x$ is also uniquely determined given $(p, q)$ as
\begin{align}
    x_{is} &= -\frac{\gamma}{M} p_{is}, &\text{for $(i, s) \in [n] \times [m]$,} \label{eq:unique-exact:4} \\
    x_{i+n} &= -\frac{\gamma}{M} - \frac{\gamma}{M^2} w_i, &\text{for $i \in [n]$,} \label{eq:unique-exact:5} \\
    \gamma &= \frac{-M^2}{2nM + \sum_{i \in [n]} w_i}. \label{eq:unique-exact:6}
\end{align}
We have shown uniqueness, assuming existence, of $(x, y)$ given $(p, q)$. Let us now argue about the existence of such an $(x, y)$, which is quite straightforward reusing our analysis above.

We are given a $(p, q)$. We first compute $\lambda$ and $\gamma$ using equations \eqref{eq:unique-exact:3} and \eqref{eq:unique-exact:6}. Then we compute $(x, y)$ using equations \eqref{eq:unique-exact:1}, \eqref{eq:unique-exact:2}, \eqref{eq:unique-exact:4}, and \eqref{eq:unique-exact:5}. Notice that $\lambda > 0$ and $\gamma < 0$ for $M = 6n$, and $x$ and $y$ are valid probability distributions. Further, we already made sure that all indices have the same utility for both players, equal to $\lambda$ and $\gamma$, respectively. Hence, having $x_i, y_i > 0$ for all $i \in [2n]$ is okay. Further, we argued in \cref{lm:encode-exact} why the choice of an action $s \in [m]$ for the $i$-th player on the left (right) side of the game $G$ is analogous to the row (column) player's choice of the action $(i,s)$ in game $(A, B)$. As we set $x_{is} = x_i p_{is}$, therefore $x_{is} > 0$ iff $p_{is} > 0$. Since $(p,q)$ is an NE of $G$, $p_{is}>0$ implies that $s$ maximizes player $i$'s utility in $G$, so $(i,s)$ is a best response in $(A,B)$. A similar argument applies to $y_{is} = y_i q_{is}$.
\end{proof}

\medskip
\noindent \emph{Mapping of the WSNEs.}
We already showed that there is a bijection between the NEs of the input bipartite polymatrix game $G$ and the constructed bimatrix game $(A, B)$. This in particular implies that computing an NE of $(A, B)$ is as hard as computing an NE of $G$. Next we show that this hardness result extends to approximate WSNEs.
We show that any $\eps$-approximate WSNE of $(A, B)$ encodes a $\delta$-approximate WSNE of $G$, for a suitable $\eps$ equal to $\delta$ divided by a polynomial in the game size. This implies that computing $\eps$-approximate WSNE of $(A, B)$ is as hard as computing a $\delta$-approximate WSNE of $G$, which fits with our broader hardness results for bimatrix games with a unique equilibrium. The proof steps are similar to those for exact NE above.

Pick any $\delta \in [0, 1)$. Let $\eps = 3\delta/32n$.
Let $(x, y)$ denote an $\eps$-WSNE of the bimatrix game $(A, B)$, where $x$ and $y$ are indexed as before:
\begin{itemize}
    \item Let $x_{is}$ be the probability that the row player plays primary action $(i, s)$. Let $x_i = \sum_{s \in [m]} x_{is}$ and $p_{is} = x_{is} / x_i$ (arbitrary if $x_i = 0$).
    Similarly, let $y_{jt}$ be the probability that the column player plays primary action $(j, t)$, $y_j = \sum_{t \in [m]} y_{jt}$, and $q_{jt} = y_{jt} / y_j$ (arbitrary if $y_j=0$).
    We shall prove that the $x_i$'s and $y_j$'s are all almost equal across $i \in [n]$ and $j \in [n]$, and $(p, q)$ is a $\delta$-WSNE of the polymatrix game $G$.

    \item Let $x_i$ and $y_j$ be the probabilities that the row and column players, respectively, play secondary actions $i, j \in [2n] \setminus [n]$.
\end{itemize}

The next lemma strengthens \cref{lm:positive-prob-exact} and shows that the two players in $(A, B)$ assign sufficiently large probabilities to all indices in the $\eps$-WSNE $(x, y)$.

\begin{lemma}\label{lm:positive-prob}
$x_i, y_i \ge 1/8n$ for all $i \in [2n]$.
\end{lemma}

\begin{proof}
The argument is similar to that of \cref{lm:positive-prob-exact} with added details for handling approximation.
Consider the bijection $f : [2n] \to [2n]$
\[
    f(i) = \begin{cases}
        i + n, &\text{if $i \in [n]$},\\
        i - n, &\text{if $i \in [2n] \setminus [n]$}.
    \end{cases}
\]
We first show that if $y_{i} < 1/8n$ for some $i \in [2n]$, then $x_{f(i)} = 0$.
Fix a column index $i$ with $y_i < 1/8n$ and consider the row index $f(i)$.
We have two cases:
\begin{itemize}
    \item $f(i) \in [n]$, i.e., $f(i)$ is a primary index.

    For playing $f(i)$, the row player gets a utility of at most $1$ from the top-left primary-primary block, as all the payoffs in the top-left block are in $[-1, 1]$.
    Further, the only other non-zero payoff for row index $f(i)$ corresponds to the column index $i$ in the top-right primary-secondary block. As $y_i < 1/8n$, so the payoff from the top-right block is less than $M/8n = 6n/8n = 3/4$. So, the row player gets a utility of at most $1 + 3/4$ for playing index $f(i)$.

    On the other hand, there must be a column index $j\neq i$ with $y_j\geq1/2n$, since the largest of the $2n$ probabilities is at least $1/2n$ and cannot be $y_i$. For the corresponding row index $f(j)$, the row player gets a utility of at least $-1$ from the top/bottom-left block and gets a utility of $y_jM\geq M/2n=3$ from column index $j$. So, the total utility for playing $f(j)$ is at least $3-1=2$, which is strictly more than $1+3/4+\eps$ because $\eps=3\delta/32n<1/4$. Therefore, $x_{f(i)}=0$.

    \item $f(i) \in [2n] \setminus [n]$, i.e., $f(i)$ is a secondary index.

    The argument in this case is similar to that in the previous case. For playing index $f(i)$, the row player gets $y_i M < M/8n = 3/4$ utility because $y_i < 1/8n$ and row index $f(i)$ has non-zero payoff only for column index $i$. On the other hand, as argued in the previous case, there must be some other row index for which the utility is at least $M/2n - 1 = 2$, which is more than $3/4 + \eps$. Therefore, $x_{f(i)} = 0$.

\end{itemize}

We now show that if $x_i < 1/8n$ for some $i \in [2n]$, then we get a contradiction.
Fix a row index $i$ with $x_i < 1/8n$ and consider the column index $f(i)$.
We again have two cases. If $f(i) \in [n]$ is a primary index, then the column player gets a utility of at least $-1$ from the top-left block and exactly $-x_i M > -M/8n = -3/4$ from the bottom-left block. On the other hand, if $f(i) \in [2n] \setminus [n]$ is a secondary column index, then the only non-zero payoff is in row index $i$; as $x_i < 1/8n$, so the column player gets a utility of at least $-x_i M > -3/4$. In either case, the column player gets a utility of at least $-1 - 3/4$ by playing $f(i)$.

Now, there must be a row index $j\neq i$ such that $x_j\geq1/2n$. For playing the corresponding column index $f(j)$, the column player gets a utility of at most $1$ from the top-left block (if $f(j)$ is a primary index) and a utility of $-x_jM\leq-M/2n=-3$ from row index $j$. So, the total utility of playing $f(j)$ is at most $-3+1=-2$, which is strictly less than $-1-3/4-\eps$ for playing $f(i)$. Therefore, $y_{f(j)}=0$. However, as $f(f(j))=j$, the argument earlier gives $y_{f(j)}=0\implies x_j=0$, contradicting $x_j\geq1/2n$. Therefore, $x_i\geq1/8n$ for all $i\in[2n]$. As $y_i<1/8n\implies x_{f(i)}=0$, and $f$ is a bijection over $[2n]$, therefore $y_i\geq1/8n$ for all $i\in[2n]$ as well.
\end{proof}

The next lemma is analogous to \cref{lm:unif-over-indices-exact} and shows that the two players randomize almost uniformly over their primary indices.

\begin{lemma}\label{lm:unif-over-indices}
$|x_i - x_j| \le \eps/M$ and $|y_i - y_j| \le \eps/M$ for all $i,j \in [n]$.
\end{lemma}

\begin{proof}
From \cref{lm:positive-prob}, we know that every secondary action is in the support, i.e., $x_{i+n}, y_{i+n} \ge 1/8n > 0$ for all $i \in [n]$.
Then each player must be getting approximately the same utility from all their secondary actions.
The row player's utility for playing $i+n$ is $M y_i$.
Since all supported actions must be $\eps$-best-responses, the utilities for actions $i+n$ and $j+n$ can differ by at most $\eps$ for any $i,j \in [n]$.
Thus $|M y_i - M y_j| \le \eps$, which implies $|y_i - y_j| \le \eps/M$.
A similar argument, using $y_{i+n} > 0$ for all $i \in [n]$, implies $| -M x_i - (-M) x_j| \le \eps \implies |x_i - x_j| \le \eps/M$ for all $i,j \in [n]$.
\end{proof}

The next lemma is analogous to \cref{lm:encode-exact} and shows that $(p,q)$ is an approximate WSNE of the polymatrix game $G$.

\begin{lemma}\label{lm:encode}
$(p,q)$ is a $\delta$-WSNE of the polymatrix game $G$.
\end{lemma}

\begin{proof}
Let us first focus on the players on the left side of $G$, corresponding to the row player’s primary indices in $(A, B)$.
We need to prove that for any player $i \in [n]$ of $G$ on the left side, if $p_{is} > 0$, then the utility that player $i$ gets for action $s \in [m]$ can be at most $\delta$ less than the utility for any other action $s' \in [m]$.
To do this, we use the fact that $p_{is} > 0 \iff x_{is} > 0$. Since $(x,y)$ is an $\eps$-WSNE, if $p_{is}>0$, then the utility that the row player of $(A, B)$ gets for action $(i, s)$ is at most $\eps$ less than any other action $(i, s')$ for $s' \in [m]$.
Essentially, we bound the utility gap between the actions $s$ and $s'$ for player $i$ in $G$ using the utility gap between the actions $(i, s)$ and $(i, s')$ for the row player in $(A,B)$.

Fix $i \in [n]$. For $s \in [m]$, denote the expected utility of player $i$ in the polymatrix game $G$ for playing $s$ against $q$ by
\[
    u_i(s, q) = \sum_{j \in [n], t \in [m]} A^{ij}_{st} q_{jt}.
\]
For $j \in [n], s, s' \in [m]$, denote the payoff difference between actions $s'$ and $s$ for player $i$ due to player $j$ on the other side as
\[
    \theta^{ij}_{s's} = \sum_{t \in [m]} A^{ij}_{s't} q_{jt} - \sum_{t \in [m]} A^{ij}_{st} q_{jt}
\]
Since all entries of $A^{ij}$ lie in $[-1, 1]$, we have $|\theta^{ij}_{s's}| \le 2$ for every $j, s, s'$. Notice that
\begin{equation}
    u_i(s', q) - u_i(s, q) = \sum_{j \in [n]} \theta^{ij}_{s's}.  \label{eq:encode:1}
\end{equation}

Let $u_A((i, s), y)$ denote the expected utility of the row player for playing primary action $(i, s)$ against mixed strategy $y$ of the column player.
Consider the two row actions $(i,s)$ and $(i,s')$ in the bimatrix game.
The utilities for these two actions against secondary column actions are identical (the secondary payoffs depend only on the index $i$ shared by both actions),
so the utility difference comes only from the top-left primary-primary block.
Therefore,
\begin{align}
    u_A((i,s'), y) - u_A((i,s), y) &= \sum_{j \in [n], t \in [m]} A^{ij}_{s't} y_{jt} - \sum_{j \in [n], t \in [m]} A^{ij}_{st} y_{jt}  \nonumber \\
    &= \sum_{j \in [n], t \in [m]} A^{ij}_{s't} y_j q_{jt} - \sum_{j \in [n], t \in [m]} A^{ij}_{st} y_j q_{jt}
    = \sum_{j \in [n]} \theta^{ij}_{s's} y_j.  \label{eq:encode:2}
\end{align}

Let $y_{\min} = \min_{j \in [n]} y_j$.
By \cref{lm:positive-prob}, $y_{\min} \ge 1/8n$.
By \cref{lm:unif-over-indices}, we have
$|y_j - y_{j'}| \le \eps/M = \eps/6n$ for all $j, j' \in [n]$, therefore
$0 \le y_j - y_{\min} \le \eps/6n$ for all $j \in [n]$.
Continuing from \eqref{eq:encode:2}
\begin{align*}
    u_A((i,s'), y) - u_A((i,s), y) &= \sum_{j \in [n]} \theta^{ij}_{s's} y_j \\
        &= y_{\min} \sum_{j \in [n]} \theta^{ij}_{s's} + \sum_{j \in [n]} \theta^{ij}_{s's} (y_j - y_{\min}) \\
        &\ge y_{\min} \sum_{j \in [n]} \theta^{ij}_{s's} - \sum_{j \in [n]} |\theta^{ij}_{s's}| |y_j - y_{\min}| \\
        &\ge y_{\min} (u_i(s', q) - u_i(s, q)) - \frac{\eps}{3},
\end{align*}
where the last inequality uses equation \eqref{eq:encode:1} and bounds on $|\theta^{ij}_{s's}| \le 2$ and $|y_j - y_{\min}| \le \eps/6n$ mentioned above.
If $x_{is} > 0$, then $(i, s)$ must be an $\eps$-best-response for the row player, so for any $s'$
\begin{align*}
    & u_A((i,s'), y) - u_A((i,s), y) \le \eps \\
    &\implies y_{\min} (u_i(s', q) - u_i(s, q)) - \frac{\eps}{3} \le \eps \implies u_i(s', q) - u_i(s, q) \le \frac{4\eps}{3y_{\min}} \le \frac{32 n}{3} \eps  = \delta.
\end{align*}
The last inequality uses $y_{\min} \ge 1/8n$.
Therefore, action $s$ is a $\delta$-best-response for the polymatrix player $i$, and $p_{is} = x_{is}/x_i > 0$ is acceptable in a $\delta$-WSNE of $G$. It's easy to check that every step in the argument above follows exactly for the column player of $(A, B)$ and the players on the right side of $G$.
Therefore, $(p,q)$ is a $\delta$-WSNE of the polymatrix game $G$ if $(x, y)$ is an $\eps$-WSNE of $(A, B)$ for any $\eps \le 3 \delta / 32 n$.
\end{proof}

Note that the constructed bimatrix game $(A, B)$ has payoffs in the range $[-M, M]$. By adding $M$ and dividing by $2M$, we can normalise the payoffs to $[0, 1]$ without affecting exact best responses or NEs. However, after normalisation, we will also need to scale the approximation parameter by $1/2M$, giving us $(3\delta/32n)/2M=\delta/128n^2$, as stated in the theorem.
\end{proof}

The following is a direct corollary of \cref{thm:bimat-pars}.
In the next two corollaries, $n$ denotes the maximum number of actions of either player in the resulting bimatrix game.
\begin{corollary}
There exists a constant $\eps > 0$ such that $(\eps/n^2)$-WSNE-\ubimat with payoffs in $[0,1]$ is \uppad-hard.
\end{corollary}

We can use the following lemma to extend the hardness result to $\eps$-NE-\ubimat.

\begin{lemma}[\cite{ChenDT09-Nash}, Lemma 3.2]
In a bimatrix game with payoffs in $[0,1]$,
given any $(\eps^2/8)$-NE,
we can find an $\eps$-WSNE in polynomial time.
\end{lemma}

\begin{corollary}
There exists a constant $\eps > 0$ such that $(\eps/n^4)$-NE-\ubimat with payoffs in $[0,1]$ is \uppad-hard.
\end{corollary}

Composing \cref{thm:gcircuit-pars,thm:bipolymat-pars,thm:bimat-pars} proves \cref{thm:unique-bimatrix-parsimonious}.
The last corollary proves \cref{thm:unique-bimatrix-UPPAD-complete-approx}; together with membership in \cref{sec:membership}, it also yields \cref{thm:unique-bimatrix-UPPAD-complete}.

\section{Membership: \ubimat to \ueol} \label{sec:membership}
In this section, we summarise results from the literature that together show that \ubimat reduces to \ueol and, therefore, is in \uppad.
The discussion below is for exact NE computation; as an exact NE is also an approximate NE, a membership result for exact NE computation carries over to approximate NE computation.

Let us define the class of all $m \times n$ bimatrix games with a unique NE as
\[
    \cU_{m,n} = \{ (A, B) \in \bR^{2 \times m \times n}  \mid (A, B) \text{ has a unique NE} \}.
\]
Let the matrix $A'$ be an $\eps$-perturbation of the matrix $A$ if $|| A - A' ||_{\infty} = \max_{i,j} | A_{ij} - A_{ij}' | \le \eps$.
$(A', B')$ is an $\eps$-perturbation of $(A, B)$ if $A'$ and $B'$ are $\eps$-perturbations of $A$ and $B$, respectively.
Jansen~\cite[Theorem 6.3]{jansen1981regularity} proved that the set $\cU_{m,n}$ is an open subset of $\bR^{2 \times m \times n}$ for all $m$ and $n$, i.e., given any bimatrix game $(A, B)$ with a unique NE, there exists an $\eps > 0$ such that every $\eps$-perturbation of $(A, B)$ also has a unique NE.
See also \cite{Viossat08-unique-robust} for a discussion of this openness result.

A known technique in the literature to show \ppad-membership of \bimat is the Lemke-Howson (LH) algorithm~\cite{lemke1964equilibrium,savani2004exponentially,vonStengel2021Nash}.
The LH algorithm is a \emph{simplex-like} algorithm for computing NEs of bimatrix games, and is a special case of complementary pivoting methods for \emph{linear complementarity problems} (LCPs)~\cite{cottle2009linear}.
For \emph{non-degenerate} bimatrix games, the LH algorithm works out of the box.
However, for \emph{degenerate} bimatrix games, the \emph{pivoting} steps of the standard LH algorithm have ties and are not well-defined.
A bimatrix game is degenerate if, for some mixed strategy of a player with support size $k$, the other player has more than $k$ pure best responses; otherwise, it is non-degenerate.

The fix to the pivoting issue uses \emph{symbolic perturbation} to break degeneracy~\cite{cottle2009linear,vonStengel2021Nash}.
We may assume that the payoffs are strictly positive, since adding a constant to each player's payoffs does not change the NEs.
The LH algorithm uses the best-response polytopes
\[
    x \geq 0,\quad B^\top x \leq \bone,
    \qquad y \geq 0,\quad A y \leq \bone.
\]
Here, normalising nonzero vectors $x$ and $y$ gives mixed strategies for the row and column players, respectively.
We perturb the $m + n$ payoff constraints by adding the distinct powers $\eta, \eta^2, \ldots, \eta^{m + n}$ to their right-hand sides.
For all sufficiently small $\eta > 0$, this makes the polytopes non-degenerate and ensures that ties do not occur in the pivoting steps.
Dividing each payoff constraint by its new right-hand side amounts to scaling a row of $A$ or a column of $B$ by a factor tending to $1$.
Hence, the perturbed polytopes are the best-response polytopes of a game whose payoff matrices tend to $A$ and $B$ as $\eta \to 0^+$.

Here, symbolic perturbation means that the algorithm does not plug in a small number for $\eta$, but rather runs the algorithm with $\eta$ as a symbolic variable tending to $0$~from above, e.g., the comparison between any two expressions is done by first comparing terms without $\eta$, and if equal then comparing terms with an $\eta$ coefficient, then with an $\eta^2$ coefficient, and so on.
For a fixed basis, i.e., a set of linearly independent tight constraints determining a vertex, the coefficient matrix is fixed and only the right-hand side depends on $\eta$.
The vertex coordinates are therefore polynomials in $\eta$ of degree at most $m + n$, with rational coefficients of polynomial bit length, so we can perform each comparison and pivot in polynomial time.
The LH algorithm terminates successfully with an NE of the perturbed game, obtained by normalising the two vectors.
Taking the limit as $\eta \to 0^+$ gives an NE of $(A, B)$, and we can compute this limit exactly in polynomial time by setting $\eta = 0$.

Let us now focus on \ubimat.
Using the LH algorithm and results from the literature~\cite[Sections 5--8]{vonStengel2021Nash}, we have the reduction from \ubimat to \eol and the \ppad-membership of \ubimat.
However, we want a reduction to \ueol and membership in \uppad.
The only remaining piece is to show that the \eol instance defined by the LH pivots on an instance of \ubimat has exactly one endpoint other than the designated source.
For a non-degenerate game, the endpoints of the graph produced by the standard LH reduction, other than the designated source, are in one-to-one correspondence with the NEs~\cite[Sections 4--6]{vonStengel2021Nash}.
This accounts for all endpoints, including those in components not containing the designated source.
If the input game is non-degenerate and has a unique NE, the graph therefore has exactly one endpoint other than the designated source and is a \ueol instance.

For a degenerate game, use the symbolic perturbation described above.
Since the perturbed matrices tend to the original matrices and $\cU_{m,n}$ is open, the perturbed game has a unique NE for every sufficiently small $\eta > 0$.
For all sufficiently small $\eta > 0$, every LH comparison gives the same outcome as its symbolic comparison, so the resulting graphs have the same endpoints.
The symbolic graph therefore has exactly one endpoint other than the designated source.
Hence, \ubimat reduces to \ueol and is in \uppad.

\subsection*{Acknowledgements}
We would like to thank the reviewers for useful comments and suggestions, and Kristoffer Arnsfelt Hansen, Chethan Kamath, and Rahul Savani for helpful discussions. A.G.\ and A.H.\ completed part of this work while at the University of Oxford.
A.G.\ and P.W.G.\ were supported by EPSRC Grant EP/X040461/1 ``Optimisation for Game Theory and Machine Learning''. A.G.\ was also partially supported by ERC Grant 101198689.

The authors did not use any AI tools to obtain the results presented in this work. The paper was written by the authors. AI was only used for copy-editing, proofreading, and making figures.

\bibliography{ref}

\end{document}

%% file: macros.tex
\usepackage[margin=1in]{geometry}
\usepackage{amsmath,amsthm,amsfonts,amssymb,bm,bbm}

\usepackage[linesnumbered,ruled,vlined]{algorithm2e}

\usepackage{mathtools}
\usepackage{hyperref}
\usepackage{graphicx}
\usepackage[mode=buildnew]{standalone}
\usepackage{xspace}
\allowdisplaybreaks

\usepackage[svgnames]{xcolor}
\hypersetup{colorlinks={true},urlcolor={blue},linkcolor={DarkBlue},citecolor=[named]{DarkGreen}}

\usepackage{tikz}

\usepackage{colortbl}
\usepackage{array}
\usepackage{arydshln}
\usepackage{multirow}

\usepackage{microtype}
\usepackage[capitalise,nameinlink,noabbrev]{cleveref}
\usepackage{aliascnt}

\usepackage{doi}

\theoremstyle{definition}
\newtheorem{definition}{Definition}[section]

\theoremstyle{plain}
\newtheorem{theorem}{Theorem}[section]

\newaliascnt{lemma}{theorem}
\newtheorem{lemma}[lemma]{Lemma}
\aliascntresetthe{lemma}

\newtheorem{corollary}[theorem]{Corollary}

\newtheorem{claim}{Claim}

\theoremstyle{remark}

\Crefname{claim}{Claim}{Claims}

\newcommand{\eps}{\ensuremath{\varepsilon}}
\renewcommand{\epsilon}{\eps}

\DeclareMathOperator{\trunc}{\textup{\textsf{T}}}
\DeclareMathOperator{\supp}{\textrm{supp}}

\DeclareMathOperator{\bone}{\mathbbm{1}}
\newcommand{\bR}{\mathbb{R}}
\newcommand{\cA}{\mathcal{A}}
\newcommand{\cU}{\mathcal{U}}

\newcommand{\red}[1]{\textcolor{red}{#1}}
\newcommand{\blue}[1]{\textcolor{blue}{#1}}

\def\np{\textup{\textsf{NP}}\xspace}
\def\conp{\textup{\textsf{co-NP}}\xspace}
\def\fnp{\textup{\textsf{FNP}}\xspace}
\def\tfnp{\textup{\textsf{TFNP}}\xspace}

\def\ppad{\textup{\textsf{PPAD}}\xspace}

\def\UEOPL{\textup{\textsf{UEOPL}}\xspace}
\def\fixp{\textup{\textsf{FIXP}}\xspace}

\def\linearfixp{\textup{\textsf{Linear-FIXP}}\xspace}

\def\uppad{\textup{\textsf{UPPAD}}\xspace}
\def\promiseUEOPL{\textup{\textsf{Promise-UEOPL}}\xspace}

\def\gcircuit{\textup{\textsc{GCircuit}}\xspace}
\def\ugcircuit{\textup{\textsc{Unique-GCircuit}}\xspace}
\def\eol{\textup{\textsc{End-of-Line}}\xspace}
\def\ueol{\textup{\textsc{Unique-End-of-Line}}\xspace}

\def\svl{\textup{\textsc{Sink-of-Verifiable-Line}}\xspace}
\def\rsvl{\textup{\textsc{relaxed-Sink-of-Verifiable-Line}}\xspace}

\def\polymat{\textup{\textsc{Polymatrix}}\xspace}
\def\bipolymat{\textup{\textsc{Bipartite-Polymatrix}}\xspace}
\def\bimat{\textup{\textsc{Bimatrix}}\xspace}
\def\upolymat{\textup{\textsc{Unique-Polymatrix}}\xspace}
\def\ubipolymat{\textup{\textsc{Unique-Bipartite-Polymatrix}}\xspace}
\def\ubimat{\textup{\textsc{Unique-Bimatrix}}\xspace}

\newcommand{\val}[1]{\boldsymbol{\mathrm{x}}[#1]}
\newcommand{\valonly}{\boldsymbol{\mathrm{x}}}

\newcommand{\up}{+}
\newcommand{\down}{-}
\def\newbrouwer{$(\up,\down,0)$-\textup{\textsc{Brouwer}}\xspace}

\newcommand{\indicircuit}{\tilde{C}}